# Scientific abstracts changed course as one generation of chatbots replaced another

Xiang-Yu Jia[1]*, Yi-Xin Cao[2], Xiao-Yong Yan[1]*

[1]School of Systems Science, Beijing Jiaotong University; Beijing, China.

[2]School of Languages and Communication Studies, Beijing Jiaotong University; Beijing, China.

*Corresponding author. Email: xiangyujia@bjtu.edu.cn (XYJ); yanxy@bjtu.edu.cn (XYY)

**Abstract:** A chatbot gives millions of writers the same wording habits, and its developer replaces it every year or two. From 2021 to late 2026, function words in scientific abstracts (“the,” “of,” “while”), normally the most stable words, changed about as much as in the two decades before. Abstracts took up habits of the chatbots of 2024; as those of 2025 replaced them, abstracts lost what set the old generation apart and gained habits of the new one. Papers by returning submitters turned as well, so newcomers alone do not explain the turn. Speech in one court and on one television network showed no comparable change. A literature’s wording can turn within 2 years as the machines that help write it are replaced.

Language change spreads from person to person, and therefore slowly. Children and newcomers learn a slightly different language from the one around them (*1*), and most adults keep the habits of their youth (*2*). As a rule, common words are replaced, and their forms change, only over centuries (*3–5*). Change is also regular: Writers of the same era share function-word habits (*6*), frequent words change more slowly than rarer ones (*7*), and over half a century or more, the vocabulary of printed books changes at similar rates across languages (*8*). Norms set from above, by an academy or style guide, can spread faster (*9, 10*), but only for the forms a rule names.

Since late 2022, written language has had a source of another kind. A chatbot built on a large language model delivers the same wording habits to every user at once, and within a year or two its developer replaces it with one that writes differently (*11, 12*). Chatbots now help write text in science (*13*), in public life (*14*), and on the web (*15*). They write differently from people (*16*) and favor certain words (*17*). The sudden rise of “delve” and similar terms suggests that a large, growing share of scientific papers has passed through a chatbot (*13, 18*); by one estimate, 89% of open-access biomedical papers of December 2025 had done so (*19*). The vocabulary and sentence structure of scientific prose have shifted as well (*20, 21*), in some respects faster than before ChatGPT (*22–24*). Some favored words have spread into podcasts (*25, 26*) and news across many languages (*27*), whereas others have since receded (*28–31*), perhaps because authors avoid telltale words (*28, 32*) or newer chatbots use them less (*29*).

How well such words measure the use of chatbots is disputed (*33, 34*). Fits to word frequencies suggest that the style of GPT-3.5 gave way to that of newer chatbots (*29*). Yet scientific prose had been shifting for decades, toward harder-to-read texts (*35*) and words such as “novel” and “robust” (*36*). Neither approach shows how far wording as a whole has moved compared with ordinary drift or whether it has changed course. We put recent and ordinary change on one scale built from the commonest words, long used to tell authors apart (*37*), track scientific abstracts over three decades, and show that they turned as one generation of chatbots replaced another.

## A scale marked in years of ordinary change

To compare two bodies of text, we measure how easily a simple classifier tells them apart, an approach used to gauge the divide between political parties (*38, 39*). So that topics weigh less, the classifier sees only the 300 commonest words; all other words become the same blank. The distance $d'$ is computed from how often, given one unseen 100-word stretch from each side, the classifier ranks the two correctly, that is, can tell which is which. At 0, the two sides cannot be told apart; at 2.3, the ranking is right in 95% of cases.

On this scale, contemporary groups sit close together (Fig. 1A). Across 14 European parliaments and the US Congress, women and men differ by a median $d'$ of 0.12, and government and opposition (13 parliaments; in the US, the two parties) by 0.26. Time opens a wider gap: US Congress speeches differ from those of 2015 to 2016 by 0.44 across 22 years and by 2.36 across 142 years (Fig. 1B). Other records drift from their present, each at its own pace. Each thus serves as a clock: We convert a distance into years of ordinary change by finding how far back in the same record an equal distance appears. Chatbots sit far out: Abstracts that six chatbots of 2023 and 2024 wrote for titles of real papers differ from abstracts by people by 2.3 to 3.9.

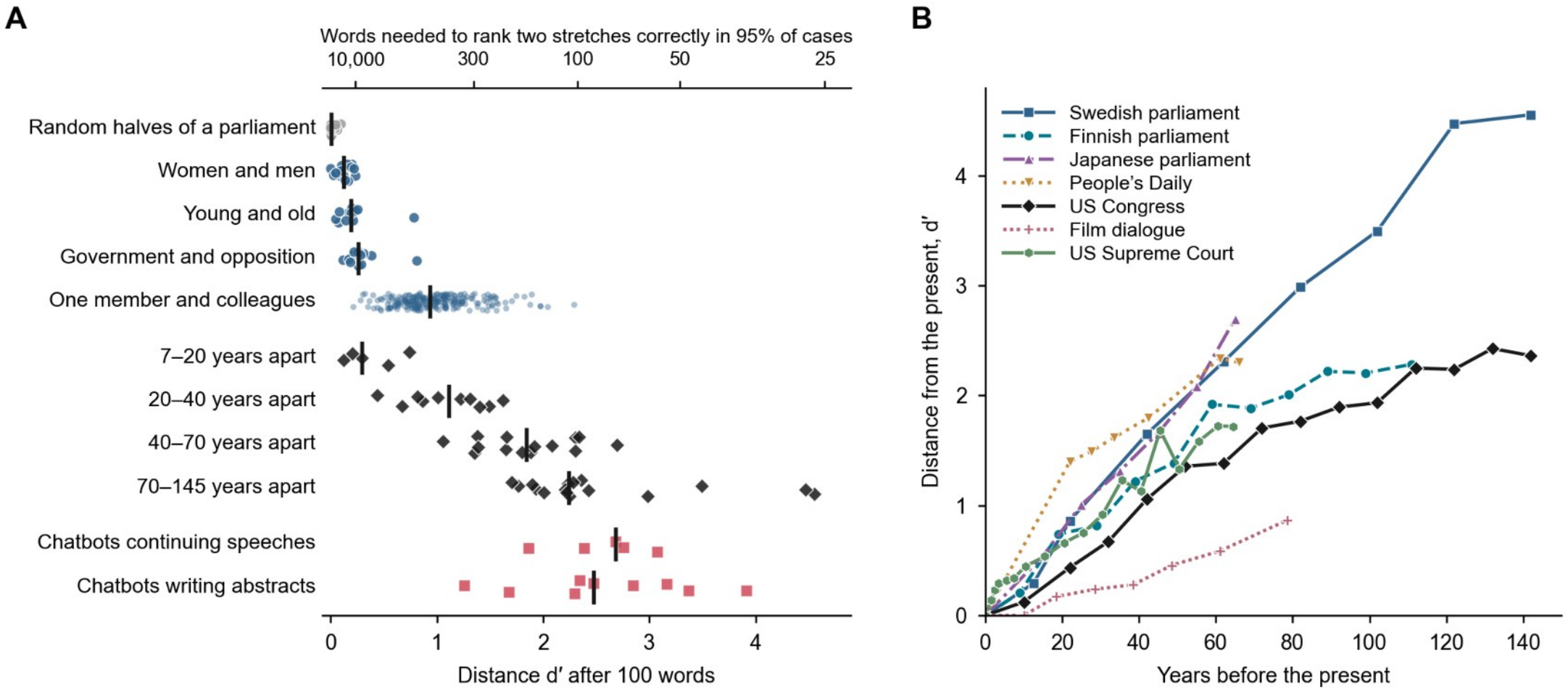

**Fig. 1. A common scale for people, periods, and chatbots.** **(A)** Distance $d'$ after 100 words between groups of people, between periods, and between chatbots and people. Each point represents one parliament, one member of the US Congress, one period in one of five records [all in (B) except film dialogue and the court], or one chatbot in one language; vertical bars show medians. In the next-to-last row, one chatbot continued speeches in four languages and another in English; in the last, six chatbots of 2023 and 2024 wrote abstracts for titles, and three of late 2026, the nearest to people, continued abstracts. The upper axis converts distance into the number of words needed to rank two stretches correctly in 95% of cases. **(B)** Distance of earlier texts from the present in seven records. Each point rests on 39 to 600 speakers, articles, or films; standard deviation over random divisions, at most 0.28.

## Two decades of change in 5 years

We tracked abstracts in computer science, mathematics, physics, and the smaller fields combined (engineering, statistics, biology, economics, and finance) in the preprint archive arXiv, and in medicine and the life sciences in PubMed. Because the arXiv records give only an abstract’s latest version, we used unrevised papers, whose text dates from submission. We measured how far half-yearly samples lie from abstracts of January 2021 to June 2022, just before chatbots entered general use (Fig. 2A).

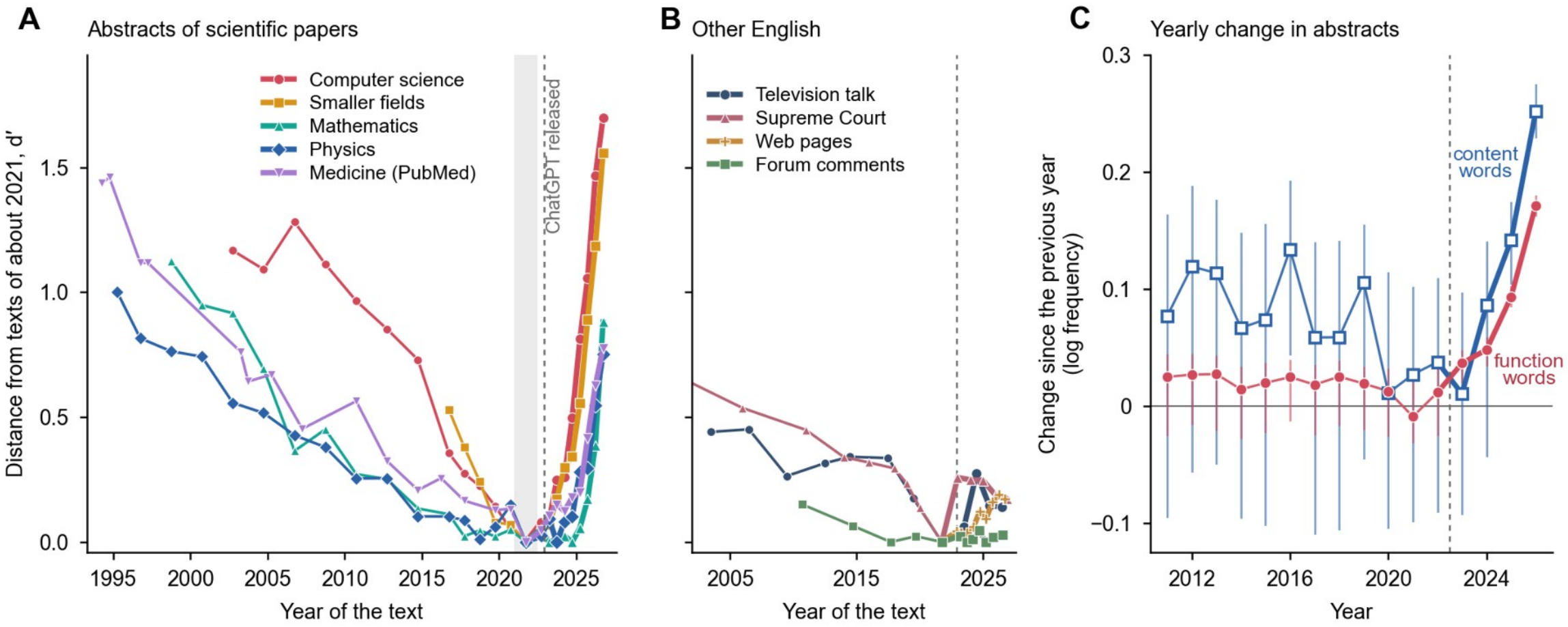

**Fig. 2. Scientific abstracts have left their ordinary pace.** **(A)** Distance of abstracts from those of January 2021 to June 2022 (gray band), by half-year; thin lines, before the band; thick, after. The smaller fields begin in 2016 because their mix of subjects differed earlier. Each point rests on 152 to 600 abstracts; standard errors, estimated by resampling for 71 of the 107 points, are at most 0.18. **(B)** The same for spoken English, forum comments, and web pages; reference, the 2020 and 2021 terms for the court, 2020 to 2022 for television and the forum, and January 2021 to October 2022 for web pages. Points rest on 408 to 1100 passages of transcripts or comments, 560 or 700 turns in court, or up to 1200 web pages; 95% confidence intervals (CIs) for the latest speech and comments, from separate resampling, are at most 0.34 wide. **(C)** Change in the frequencies of 121 function words and 206 content words from one year to the next (logarithmic scale, sampling noise removed, so small changes can fall below 0; root mean square of four arXiv fields, up to 1800 abstracts per field and year; bars, 95% CIs). Dashed lines mark ChatGPT’s release.

Backward from 2021, distance grows slowly; forward, it climbs steeply. In the second half of 2026 (through October), physics abstracts stood as far from 2021 as abstracts written 24 years before it [95% confidence interval (CI), 16 years to beyond the record]. The equivalent is 20 years in mathematics (16 to beyond the record) and in medicine (12 to 24). Computer science stood farther from 2021 ($d' = 1.70$) than at any earlier time in its record, which begins in 2002. The smaller fields stood almost as far (1.56). In 2025 and 2026, by contrast, argument before the US Supreme Court and talk on one television network stood no farther from the last years before ChatGPT than in 2017 (Fig. 2B).

On arXiv, the speedup was greatest in words that are normally most stable. Over the 5 years up to 2021, frequencies of 121 function words, such as “the,” “of,” and “while,” moved a quarter as far as those of 206 common content words (0.08 against 0.32 on a logarithmic scale, sampling noise removed). Over the next 5 years, content words moved 1.2 times as far as before (95% CI, 1.1 to 1.3), but function words 3.5 times as far (3.2 to 3.8). The change is still accelerating: From 2025 to 2026, function words moved by 0.17 (root mean square, four fields); in no year from 2011 to 2022 had this value exceeded 0.03 (Fig. 2C). In medicine, both kinds of words sped up (table S1).

Judged by function words alone, abstracts of late 2026 stand 21 years from 2021 in medicine (95% CI, 13 to 27), 24 in physics (16 to beyond the record), and beyond the record in mathematics (lower limit, 16) and computer science. Comparing function-word frequencies without a classifier puts them 25 years away in medicine and beyond the record in the other three. With all 300 words, this comparison gives only 8 to 16 years on arXiv, because topics drift in ordinary times too (table S1). The two decades thus concern the words that hold sentences together, not what abstracts are about.

## The turn

By 2026, abstracts had changed course, as individual words show (Fig. 3, D and E). “Various” rose to 1.6 times its former frequency by 2024 and fell to 0.3 times by late 2026; “research,” “approach,” and “our” followed the same arc. Between 2021 and 2026, 66 of 1024 common words rose and then fell, each time by a factor above 1.2 and beyond sampling noise; in four earlier windows of equal length, only one word did. Other words did not return: “While” is twice as frequent as in 2021, whereas “of” (*29*), long in slow decline, has lost more than a third of its frequency.

Taken together, the changes of the 300 commonest words have a direction; the cosine of the angle between two such changes is 1 if they point the same way, 0 if at right angles, and −1 if opposite. Until 2024, abstracts moved roughly along the course of the decade before (Fig. 3A): The cosine between their changes from 2012 to 2021 and from 2021 to 2024 is 0.57 (95% CI, 0.44 to 0.69), although two earlier stretches, 2010 to 2016 and 2016 to 2021, agree more closely (0.86). From 2025 to 2026, abstracts left the course of 2012 to 2021 (−0.21; −0.28 to −0.14) and moved as far as in the 4 years before. That step undid 43% of the change of 2021 to 2024 (27 to 58%) but led mostly somewhere new (materials and methods).

If scientists take their wording from chatbots, replacing the chatbots in use should turn abstracts toward the newer ones. To test this, we define a chatbot’s habits by its shift: how much it raises or lowers each common word’s frequency relative to people writing from the same sources. For any date, we fit an older and a newer chatbot’s shifts together to measure how much of each shift abstracts have taken on. We call each weight a strength: 1 means abstracts show that chatbot’s full shift, and 0 means its habits explain nothing beyond the other’s.

We compared an older and a newer chatbot from one developer, GPT-4o (released May 2024) and GPT-5 mini (August 2025), which continued the same academic articles (*40*) (Fig. 3B). Each stands for its generation: Earlier chatbots shared some of its habits, which could thus reach abstracts before its release (supplementary text). Abstracts took up GPT-4o’s habits from 2023 on, to a strength of 0.11 in early 2025 (95% CI, 0.09 to 0.12). By late 2026, what set it apart was gone (−0.03; −0.05 to −0.01), whereas habits that both share remained (table S2). GPT-5 mini’s habits were absent in early 2024 (0.00; −0.02 to 0.02), when its knowledge ends, according to its developer (*41*). They reached 0.07 (0.05 to 0.10) in early 2025 and 0.25 (0.22 to 0.27) in late 2026. In ordinary times, both strengths rose by 0.01 a year. A strength is not a share of abstracts. Together, the shifts describe 19% of the squared change since 2021, little more than of earlier drift; the turn shows in the strengths’ opposite course.

This exchange occurred in every arXiv field, with function words alone, and with a fixed subject mix (fig. S1 and table S2). Biomedical preprints, dated by first posting, repeat it. In 29,625 abstracts from bioRxiv and medRxiv (*42*), old habits fell from 0.13 in late 2024 to 0.01 (−0.03 to 0.04), and new ones rose from 0.00 in early 2024 to 0.30 (0.26 to 0.34) in late 2026 (table S2). In PubMed, where publication lags, the exchange was still under way. All five fields moved in step: The cosine between the function-word changes of two fields averaged 0.51 from 2016 to 2021 (95% CI, 0.31 to 0.83) and 0.86 from 2021 to 2026 (0.83 to 0.90).

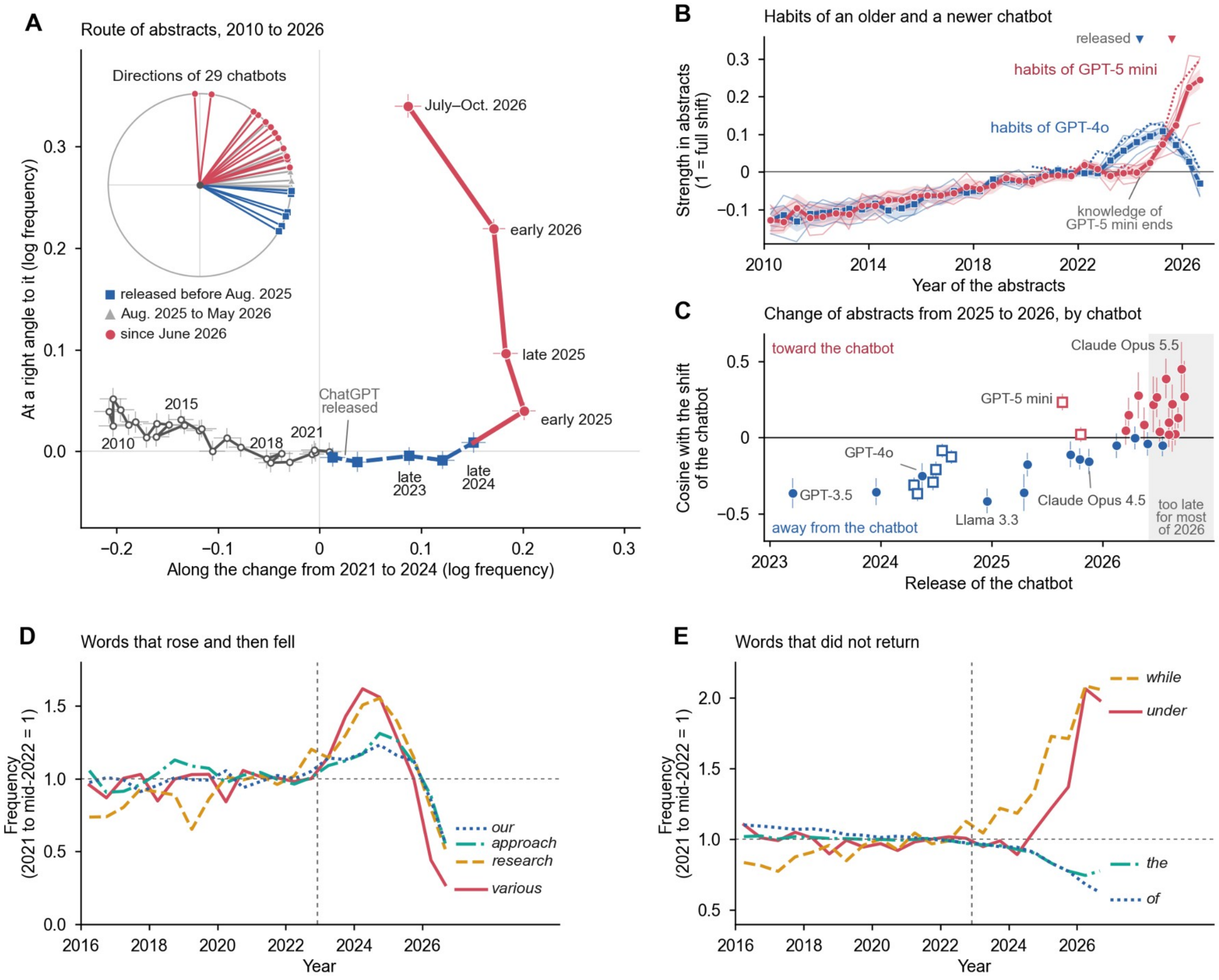

**Fig. 3. Abstracts turned from the habits of older chatbots toward those of newer ones. (A)** Route of abstracts by half-year (mean of four fields of arXiv; gray, until mid-2022; blue, to late 2024; red, since 2025; bars, 95% CIs), plotted along the change from 2021 to 2024 (horizontal) and the part of the 2025–2026 change at a right angle to it (vertical). Inset, directions of the shifts of 29 chatbots in the same plane. **(B)** Strength in abstracts of the habits of GPT-4o (squares) and GPT-5 mini (circles), fitted together; 0, abstracts of 2021 to mid-2022; 1, full shift. Triangles mark the first release of each. Thick lines, mean of four arXiv fields, with 95% CIs; thin lines, single fields; dotted lines, bioRxiv and medRxiv. **(C)** Cosine between the change of abstracts from 2025 to 2026 and each chatbot’s shift, by date of release. Circles, 29 chatbots that reworked web pages; squares, eight chatbots that continued academic articles. Red, abstracts moved toward the chatbot; blue, away from it. Bars, 95% CIs; gray area, released since June 2026. **(D and E)** Frequency of eight common words in abstracts (geometric mean of four fields). Vertical dashed lines mark ChatGPT’s release.

The match follows release dates across developers. In a second collection, 29 chatbots from 14 developers, released between March 2023 and September 2026, polished, rewrote, or imitated web pages written by people (*43*). The cosine between a chatbot’s shift and the 2025 to 2026 change in abstracts is positive if abstracts moved toward its habits and negative if they moved away (Fig. 3C). It rises with the date of release (Spearman rank correlation, 0.78; 95% CI, 0.50 to 0.90). Abstracts moved away from all six chatbots released before August 2025 (−0.42 to −0.18) and toward 12 of the 13 released since June 2026 (−0.05 to 0.45; in seven, the 95% CI excludes zero). These 13 came too late to shape most abstracts of 2026 but share habits with the 10 before them (materials and methods). The 10 share many habits with the older six, so their cosines scatter around zero (−0.16 to 0.28). When the two groups are fitted together, abstracts moved toward the 10 (strength, 0.39; 0.33 to 0.48) and away from the six (−0.52; −0.60 to −0.44).

Most of the order by release date lies between generations: Among the 23 released since August 2025, it is weaker (0.57; without the six by Anthropic, 0.27). It does not depend on chatbots having learned from abstracts of 2026: Eleven of the 29 know only earlier texts, according to their developers, and show the same order (0.90; one-sided permutation test, $P < 0.001$). It holds for texts that were only polished, in each arXiv field, with function words alone, and on bioRxiv and medRxiv (0.68 to 0.81). From 2021 to 2024, abstracts matched older chatbots better (−0.57), and in eight ordinary periods before 2022, the correlation lay between −0.43 and 0.19.

The habits of chatbots foretell which words move (examples in table S3). Of the 100 words that most separate two chatbots of 2025 from six of 2024 (all eight continued the same articles), 75 shifted toward the newer ones from early 2025 to late 2026 (chance, 49; forecast for 2027, table S4). On the same test, earlier trends foretell only 44 to 52 (supplementary text).

## The same submitters, different wording

Fields also change when younger authors enter, the main source of change in a century of fiction (*44*). Here, papers uploaded to arXiv by the same submitters changed too. We built a scale from texts by people to texts by eight chatbots of 2024 and 2025, with the gap as its unit. Between a paper of 2018 to mid-2022 and one of mid-2025 or later, the same submitters moved by 0.52 in computer science, 0.44 in the smaller fields, 0.29 in physics, and 0.25 in mathematics (Fig. 4A); between one of mid-2013 to 2017 and one of 2018 to mid-2022, by at most 0.05. Function words in these papers changed seven times as much as in that earlier interval (95% CI, at least 4.6), and content words twice as much (1.4 to 4.0 times).

Returning submitters also made the turn (Fig. 4B). In 8947 pairs of papers, one of mid-2024 to mid-2025 and one of April to October 2026, the strength of GPT-4o’s habits fell by 0.10 (95% CI, 0.08 to 0.11) and that of GPT-5 mini’s rose by 0.18 (0.16 to 0.20), almost as much as in abstracts in general (0.12 and 0.20). The exchange shows in each field, and the 29 chatbots line up by release here too (rank correlation, 0.76; 0.47 to 0.90; fig. S2).

If half of recent abstracts still followed the word use of the years before ChatGPT, the most human-like end of the scale from people to chatbots would keep at least half of its former share of abstracts. The fraction it has kept is thus an upper limit on the share that still follows the old use: 8% in computer science in late 2026 (97.5% upper bound, 19%) and 14% in the smaller fields (28%), against 38 and 63% after 5 years of ordinary change; in physics, medicine, and mathematics, 38 to 50% (65 to 76%) (Fig. 4C and table S1).

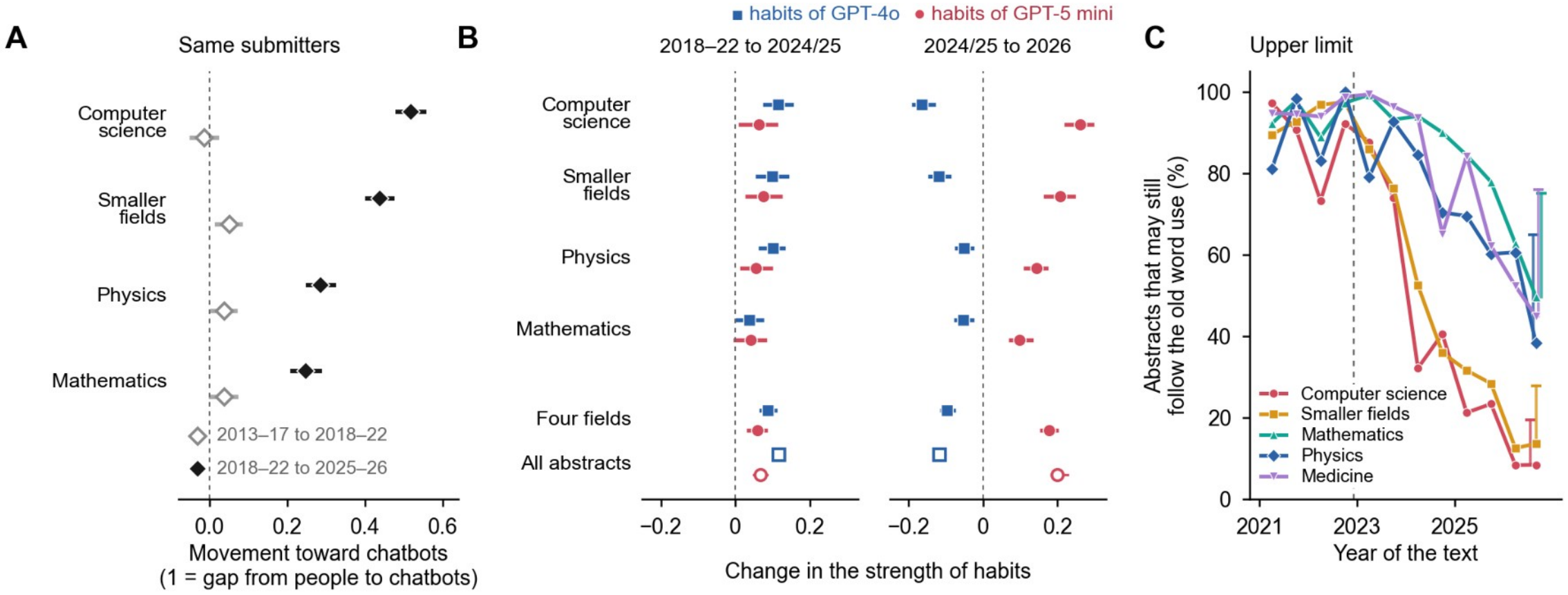

**Fig. 4. Papers by the same submitters made the turn.** **(A)** Movement toward chatbots between two papers by the same submitter (1, the gap between people and chatbots; 1500 pairs per field and comparison). **(B)** Change in the strength of the habits of GPT-4o and GPT-5 mini between two papers by the same submitter (filled; 3549 pairs on the left, 8947 on the right) and in all abstracts of the same periods (open). Bars in (A) and (B), 95% CIs. **(C)** Upper limit on the share of abstracts that can still follow the word use of mid-2020 to mid-2022; bars at the right, 97.5% upper bounds; dashed line, ChatGPT’s release.

## Why abstracts turned

Authors themselves might have caused the turn by avoiding telltale words (*28, 32*) or by telling chatbots to do so. Of 228 words that three chatbots of 2024 all use at least twice as often as people, 14, such as “crucial” and “leveraging,” are on our list of words publicized as signs of a chatbot. They rose to 2.15 times their former frequency by early 2025 and fell to 0.71 times by late 2026. The other 214, such as “governing” and “accurately,” are not, yet they rose to 1.37 and fell back to 0.99 times. Such avoidance may explain why publicized words fell below their former level, but not why the others fell with them or why abstracts took up the habits of the next chatbots. The one such instruction we could test, on web pages, does not account for the turn either (supplementary text).

How much of the change comes straight from chatbots is uncertain. Among arXiv papers that a detector scored, the more text it attributed to chatbots, the closer the abstract came to the wording of such text, though less clearly to that of GPT-5 mini. Papers in whose bodies it found no such text joined the turn as well (supplementary text and fig. S3). Some of them had probably passed through a chatbot unnoticed (*12*); in others, authors may have adopted chatbot wording, as people do after a short conversation with one (*25*). The texts alone cannot separate the two.

## Speech in court and on television

People who read chatbot text daily might come to speak like chatbots, yet no such change appears on our scale (Fig. 2B). In function words, the habits of GPT-5 mini reached a strength of 0.27 in abstracts of late 2026 but at most 0.07 in court and 0.04 on television (2025 and 2026; upper ends of 95% CIs including scatter between years). Written records differ: Web pages moved somewhat as chatbot pages spread (supplementary text), and comments in a technology forum show a trace (0.07 in July 2026; 95% CI, 0.04 to 0.09). Smaller shifts in speech, such as single-word effects in podcasts (*25, 26*) and conference talks (*45*), remain possible.

## Discussion

In 5 years, function words in abstracts changed about as much as in the two decades before, and abstracts turned as chatbots were replaced (see also figs. S4 to S8 and tables S5 to S7). Printing (*46*), broadcasting, and the internet altered who could address whom, and television may speed up a change already under way (*47*). Yet apart from rules set from above, new usages passed from person to person. A chatbot instead changes hundreds of habits at once, for every user. In experiments, texts written with a language model’s help were more alike (*48, 49*). This common source can explain why even function words, which writers rarely notice, changed so fast; why fields as distant as mathematics and medicine moved together; and why the change has not settled: Before one set of habits could spread to everyone, the next arrived. If machines take part in cultural evolution this way (*50*), what is new in a chatbot at release foretells in part which words will rise and fall.

Gauges of chatbot use built on telltale words can become unreliable. The share of computer science abstracts with at least one of the 14 publicized words rose from 45% in 2021 to 74% in early 2025 and fell to 27% in late 2026, even as wording kept changing. Detectors trained on one generation of chatbots can miss the next (*12*). Studies that read cultural or scientific trends from word frequencies (*36, 51*) may find breaks after 2022 that need not reflect what scientists think. Chatbots trained on recent literature learn from texts shaped by their predecessors, which can degrade them (*52*).

Our measure concerns common words in English abstracts, not the quality or truth of what is said, and describes populations of texts, not single papers. Many other features of full texts kept their course through 2025 (*53*). We have observed one turn and compared a sample of the chatbots in use.

**Acknowledgments:** We acknowledge the use of generative AI in this work. Under our direction, Claude Code with Claude Opus 5.6 (Anthropic) was used for writing and running the code for the computations and figures, for checking the results, and for preparing the text. Details are given in the supplementary materials. We initiated and directed the study, set its scope, guided the analysis and the writing, and finalized the scientific interpretation; we checked the code, the numerical results, and the cited sources, and take full responsibility for the content.

**Funding:** National Natural Science Foundation of China grant 72271019 (XYY)

**Author contributions:**
Conceptualization: XYJ, YXC, XYY
Methodology: XYJ, YXC
Investigation: XYJ
Funding acquisition: XYY
Project administration: XYY
Supervision: XYY
Writing – review & editing: XYJ, YXC, XYY

**Competing interests:** Authors declare that they have no competing interests.

**Data, code, and materials availability:** All source texts are public and are available from the sources cited in the supplementary materials. The source data of all figures (data S1), programs, result files, lists of the sampled arXiv papers, and the abstracts continued by chatbots for this study are available from the corresponding authors on request and will be deposited in a permanent public repository on publication. The continuations of speeches are not distributed, because they attribute invented words to real people. The verdicts of the detector on passages of arXiv papers are © Pangram Labs and are available at https://huggingface.co/datasets/woog/alphaxiv-pangram-results; we report statistics derived from them. No materials were created.

## Supplementary Materials

Materials and Methods

Supplementary Text

Figs. S1 to S8

Tables S1 to S7

References (*54–84*)

Data S1 (available from the authors on request)

# Supplementary Materials for

# Scientific abstracts changed course as one generation of chatbots replaced another

Xiang-Yu Jia, Yi-Xin Cao, Xiao-Yong Yan

Corresponding authors: xiangyujia@bjtu.edu.cn; yanxy@bjtu.edu.cn

**The PDF file includes:**

Materials and Methods
Supplementary Text
Figs. S1 to S8
Tables S1 to S7

**Other Supplementary Materials for this manuscript include the following:**

Data S1. Source data of the figures, tests, and tables (.xlsx), available from the authors on request

## Contents

# Materials and Methods

## *Abstracts*

arXiv records (3.2 million papers; snapshot of 27 October 2026) give the identifier, the primary category, the number of versions, and the abstract of the latest version (*54*). We kept papers with a single version and an abstract of at least 105 words (1,388,643 papers) and dated them by the day on which this version was created, which falls in a different half-year from the month in the identifier for 0.7% of the papers used. Fields are computer science (cs), mathematics (math), physics (astro-ph, cond-mat, gr-qc, hep, math-ph, nlin, nucl, physics, quant-ph), and the smaller fields together (eess, stat, q-bio, econ, q-fin). In this last group, engineering made up 9% of the abstracts in 2012 and 53% in 2021, so we do not convert its distances into years. (Until 1999, it would have consisted almost only of archives that arXiv has since closed, such as chao-dyn and cmp-lg; no result uses it before 2010.) Papers with a single version made up 57% of all papers of 2021 and 75% of those of 2026, which have had less time to be revised; 80% and 89% of their abstracts were long enough. This last share has grown for decades, from 55% in 1999 to 97% in 2026 in computer science, from 46 to 91% in physics, and from 29 to 60% in mathematics, so the abstracts used from early years represent a smaller part of the papers of their time. Up to 1500 abstracts per field and half-year were chosen by a hash of the identifier (267,074 in all, listed in our archive; five papers occur twice). This archive holds the programs, results, and lists of this study and the prompts for the continuations (see “Data, code, and materials availability” in the main text). The first 1100 of each field and half-year were cleaned as described under “Words,” and up to 900 that still had at least 98 words were kept. In all samples of abstracts from arXiv, PubMed, bioRxiv, and medRxiv, only the first 170 words of an abstract were used (for the abstracts that chatbots continued, words 61 to 190). Figure 2A uses at most 600 abstracts per point, about 65,000 in all.

PubMed records come from the 2026 baseline and update files (*55*). We took English abstracts of at least 105 words from 27 files spread over 1994 to 2026 (551,355 abstracts), dated them by the month in which the record entered PubMed, removed section headings, and used half-years with at least 4000 abstracts, from which up to 900 were chosen as for arXiv. There are none between early 1997 and early 2003, so dates that fall into this gap are interpolated. From 2003 on, most half-years rest almost entirely on a single file and thus on abstracts of one month or two neighboring ones (the first half of 2025, for example, on February); early 2024, late 2025, and 2026 rest mainly on two or three files, and late 2026 has no September. The confidence intervals for medicine do not cover differences between files.

Abstracts of bioRxiv and medRxiv come from the public interface of the two servers (*42*). We took pages of 30 records at even distances through each half-year from 2016 (bioRxiv) or 2020 (medRxiv) to October 2026 and kept first versions with at least 98 words, up to 900 per server and half-year (19,800 and 9825 abstracts). They are dated by the day of posting, so neither revision nor the time that a journal takes shifts them.

## *Words*

Texts were lowercased and apostrophes were removed; words are runs of letters (Chinese and Japanese texts were divided into words with the programs jieba and fugashi). In abstracts, formulas, LaTeX commands, web addresses, and single letters other than “a” and “i” were deleted. For each comparison by a classifier, words that occur fewer than three times in the reference period were dropped on both sides, the 300 commonest remaining words of the reference were kept, and all other words were replaced by one symbol. In the long parliamentary records of Fig. 1B and in court, forms of address and procedure (for example, “speaker,” “yield,” and “counsel”) were not counted among the 300, nor were four words of datelines and bylines in *People’s Daily*; in the comparison of 14 European parliaments, contributions by the chair were left out instead.

Analyses of word frequencies (Figs. 2C, 3, and 4B) use one list for all samples: the 300 commonest words of abstracts of 2021 to mid-2022 in the four fields of arXiv together, 94 function words and 206 content words, such as “model,” “data,” and “learning.” Analyses of function words alone use the 121 function words among the 600 commonest words of the same abstracts; the scores of fig. S3B and the analyses of speech and comments use those among the 600 commonest words of their own reference texts. As function words, we count articles, pronouns, prepositions, conjunctions, auxiliary verbs, negations, quantifiers, small numbers, and connecting adverbs (fw.py in the archive lists them). The prediction of single words, where it includes PubMed, and fig. S4 use the 300 commonest words of all five fields, and the distances in table S1A use the words of the field itself (110 to 119 function words).

### *Distance*

For two sets of texts, authors were divided at random into training (65%) and test (35%) sets. Speakers, users, websites, programs, papers, or prompts that occur on both sides were assigned to training or test once for both sides, so that none of them is in both training and test. Abstracts were divided by paper; two papers by one author can fall into different sets. At most 200 words of a text were used: in abstracts, court, and comments, the first; in long speeches and newspaper articles, those after an opening of 50 to 300 words (600 characters in Japanese, 450 in Chinese); in films, those from the 601st word on (before 1985, two to four such stretches per film, 900 words apart); and in web pages, those from a random point. Whole training texts, up to about 9000 words a side, were cut into stretches of 50 words, the same number on both sides. A logistic regression with an L2 penalty ($C = 0.3$ in scikit-learn, the inverse of the penalty weight) was trained on the counts of visible words and of pairs of neighboring words that occur in at least four stretches. It then scored one stretch of 100 words from a random place in each test text (up to two for longer texts such as speeches and newspaper articles). For the short continuations of abstracts in Fig. 1A, stretches of 80 words were scored and the distance was multiplied by $\sqrt{(100/80)}$. With $A$ the area under the receiver operating characteristic curve, averaged over 6 to 24 random divisions (one or two per round where texts were resampled), $d' = \sqrt{2}\,\Phi^{-1}(A)$, where $\Phi$ is the standard normal distribution function; when the scores on both sides are normal with equal spread, this is the gap between the average scores divided by the spread. Values of $A$ below 0.5, which can arise by chance between texts that do not differ, count as 0.5. $A$ is limited to 0.9995, so $d'$ cannot exceed 4.65 (5.20 for these continuations). If evidence accumulates in proportion to the number of words $n$, $d'$ grows as $\sqrt{n}$, and the number of words needed for $A = 0.95$ is $100\,(2.33/d')^2$; the upper axis of Fig. 1A rests on this assumption. In abstracts, each paper counts as its own author. Values for the same period differ by up to about 0.25 between figures because the samples, including those of the reference period, differ.

### *Records of speech and print*

The records are the US Congress, 15 congresses from 1873 to 2017 (*56*); the Swedish parliament, 1867 to 2024 (*57*); the Finnish parliament, 1908 to 2021 (*58*); the Japanese Diet, 1950 to 2022 (*59*); the Chinese newspaper *People’s Daily*, 1957 to 1965, 1980 to 2003, and 2023 to 2025 (*60*); the parliaments of 14 European countries, 2015 to 2022 or longer (France, 2017 to 2022) (*61*); and the dialogue of 2180 films (*62*). In the Estonian records, too few members are marked as belonging to government or opposition to compare the two. “Young and old” in Fig. 1A compares members with the latest 30% and with the earliest 30% of birth years (counted over speeches) in the 11 parliaments for which enough of these years are given. Each point of Fig. 1B rests on 309 to 534 members of the US Congress, 346 to 388 of the Swedish, 169 to 286 of the Finnish, or 229 to 325 of the Japanese parliament, 600 newspaper articles, 39 to 485 films, or 112 to 259 speakers in court. The present of Fig. 1B and fig. S7 is 2015 and 2016 in the US Congress, 2012 to 2021 in the Swedish, 2019 to 2021 in the Finnish, and 2010 to 2022 in the Japanese parliament, 2023 to 2025 in *People’s Daily*, 2012 to 2023 in films, and the 2020 and 2021 terms in court; years are counted from about the middle of these periods. For 233 members of the US Congress who spoke often in 2015 to 2020, 72 speeches each were compared with one speech each by 72 colleagues; these speeches come from another edition of the Congressional Record, which covers 1995 to 2026 (*63*). In this comparison alone, one speaker is in training and test, with different speeches, because the question is how far one speaker stands from the others.

Argument before the US Supreme Court covers the 1956 to 2019 terms (*64–66*) and the 2019 to 2026 terms (*67*). We used turns of at least 105 words by justices and counsel; no speaker appears in both training and test sets, and the reference is the 2020 and 2021 terms. During the first of these two terms, the court heard argument by telephone, with questions in a fixed order. A term begins in October; in the figures, it stands at its middle (that of 2026, which had just begun, at November). Television talk consists of transcripts of CNN programs (*68*) on evenly spaced days in 14 years between 2003 and 2026, without speaker names and stage directions. From each transcript, we took one passage of 200 words in every 800, at most 10 (408 to 1460 passages a year, from 22 to 35 programs); no program appears in both sets, but one person can appear in several programs. Forum comments, which are written, are a random 14% (at most 4500 a month) of the comments of at least 110 words on Hacker News (*69*) in 16 months between 2010 and 2026, at most two per user and month; quotations, code, and links were removed, and names were replaced by hashes on download. Figure 2B uses at most 1100 passages or comments per point. The reference for television and the forum is 2020 to 2022. Intervals come from resampling speakers, programs, or users. The results hold for these records: one court, one broadcaster, and one forum.

Web pages come from random samples of 5000 English pages for each of 62 months of web crawls between January 2021 and August 2026, labeled by a detector after sampling (*15*). Until June 2025, the pages come from a filtered collection of such crawls; from July 2025, from crawl files that the makers of the samples passed through the same filters but without removing duplicates. The reference is January 2021 to October 2022. Of each half-year, we used a random 55% of the pages. Each point rests on up to 1200 of the 4377 to 13,727 among them that are long enough, compared with up to 1500 pages of the reference; one stretch per page was used, and no site appears in both sets.

### *Years of ordinary change*

For each field, abstracts were resampled with replacement in the reference period, in 9 to 15 earlier half-years with at least 200 abstracts (on arXiv, the second halves of even years; in the smaller fields, for which we give no years, eight), and in the most recent one (39 to 202 rounds per field and list of words). In each round, the earlier distances were made monotonic in time by isotonic regression, and the time at which they equal the recent distance was found by linear interpolation. Time is counted back from the middle of the reference period, October 2021. We give medians and 95% confidence intervals (CIs). A recent distance above the highest value of this monotonic curve was recorded as lying beyond the record. Because isotonic regression averages neighboring values that are out of order, a single earlier distance can be higher. With function words, the recent distance lies above the curve in all rounds in computer science, in 74% in mathematics, and in 44% in physics, and above every single earlier distance in more than 99, in 65, and in 36%. In this calculation, the record reaches back 17 years in computer science, 21 in mathematics, 25 in physics, and 28 in medicine (Fig. 2A also shows a few older half-years).

The conversion depends on what is measured, so table S1 gives six versions. (i) With 9000 words of training text a side, small distances are underestimated. If this affected the slow drift of the past more than the recent change, the years would be too many. We therefore repeated the calculation with 36,000 words a side (30 to 55 rounds); with all 300 words, the medians fall by less than 3 years. (ii) The 300 commonest words include many that depend on the topic. With function words alone, the years stay the same or grow. (iii) A second measure needs no classifier: the root of the weighted sum of squared differences between the logarithms of word frequencies, with weights proportional to frequency and sampling noise removed as described in the next section. With all 300 words, it gives only 8 to 16 years, because content words drift fast in ordinary times: Judged by content words alone, abstracts of late 2026 stand 7 to 12 years from 2021 on arXiv. In medicine, this measure gives only 2 years (10 with all 300 words) because of a single word: “Covid,” unknown before 2020, makes up 95% of the squared distance between the content words of late 2019 and the reference (distance, 0.44; without it, 0.09). Without this word, the measure gives 15 years (18 with all 300 words). With function words, it gives 25 years in medicine and puts abstracts beyond the record in computer science, mathematics, and physics.

### *Size of yearly change*

For Fig. 2C, the abstracts of each field and year (up to 1800) were divided at random into two halves, and for each half, we computed the logarithms of the frequencies of the 121 function words or the 206 content words (0.5 added to every count), centered with weights proportional to frequency. The squared distance between two years is the weighted sum of the products of the two differences obtained from independent halves, which removes the contribution of sampling noise; it was averaged over random divisions and over the four fields. Figure 2C shows the square root of this mean; where the mean is negative, because the change is too small to measure, it shows the root of its absolute value with a negative sign. Intervals come from 200 resamplings of the abstracts. Resampling adds the noise of the original sample a second time, so the resampled squared distances were shifted to have the estimate as their mean.

The statement that the speedup was greatest in the most stable words holds for arXiv. In medicine, function words changed 2.7 times as much from 2021 to 2026 as from 2016 to 2021 (0.22 against 0.08) and content words 3.7 times as much (0.42 against 0.11), but the interval of the 0.11 reaches from 0 to 0.28.

Agreement between fields is the cosine between the changes of two fields, computed in the same way but with weights proportional to the square root of frequency, and combined over the 10 pairs of the five fields: The sum of the 10 products of the changes is divided by the sum of the 10 products of their lengths, so that pairs with larger changes count more. The plain means of the 10 cosines are 0.56 from 2016 to 2021 and 0.85 from 2021 to 2026.

### *Direction of change*

The cosine of the angle between two changes was computed from the centered logarithms of word frequencies, averaged over the four fields of arXiv, with weights proportional to the square root of frequency. All products come from independent halves of each period’s abstracts, so a period shared by two changes does not create a correlation. Intervals come from resampling the abstracts. As a yardstick for changes of ordinary times, we use the changes from 2010 to 2016 and from 2016 to 2021 (cosine, 0.86; 0.75 to 0.99). With function words alone, this yardstick is 0.67 (0.40 to 0.97), and the change from 2021 to 2024 reaches it (cosine with that from 2012 to 2021, 0.65; 0.53 to 0.79), whereas the change from 2025 to 2026 does not (−0.16; −0.24 to −0.07). With all 300 words, the change from 2021 to 2024 falls short of the yardstick (0.57; 0.44 to 0.69; table S5): Abstracts had begun to leave their course by 2024.

Figure 3A shows the plane that contains the change from 2021 to 2024 and the step from 2025 to 2026. Axes were computed from one random half of the abstracts and positions from the other, averaged over random divisions (their lengths and the right angle between them come from products of both halves); the CIs come from resampling the abstracts at the positions with the axes held fixed; fig. S5 shows the same for single fields, on axes computed from the other fields, and for function words.

Two numbers describe how far the step from 2025 to 2026 ($\mathbf{c}$) took back the change from 2021 to 2024 ($\mathbf{a}$). The share of the old change that was taken back is $-(\mathbf{a}\cdot\mathbf{c})/(\mathbf{a}\cdot\mathbf{a})$. The share of the squared length of the last step that lies along the old change is $(\mathbf{a}\cdot\mathbf{c})^2/[(\mathbf{a}\cdot\mathbf{a})(\mathbf{c}\cdot\mathbf{c})]$; it measures a return only where $\mathbf{a}\cdot\mathbf{c}$ is negative, as in the four fields of arXiv together. Because the last step is longer than the old change and points mostly elsewhere, the first can be large (43%) while the second is small (7%). With function words alone, the two are 23% (9 to 40%) and 1% (0 to 4%). In mathematics, physics, and medicine, the old change is too small for a reliable estimate of either. Table S5 gives both by field, together with the cosine between the last step and the step before it, which is positive (0.42): Part of the new direction had been taken by 2025. The last step leads clearly away from the course of 2012 to 2021 in computer science and the smaller fields; in mathematics and physics, the cosines are not clearly different from zero (−0.17 and −0.09; with function words, −0.12 and 0.24).

### *Shifts made by chatbots*

For each chatbot, the shift is the difference in centered log frequencies of the common words between its texts and people’s texts from the same source. There are two main sources (table S6; for two others, see “Shifts on other tasks”). One is the set of 1227 academic articles of the Human-AI Parallel corpus that eight chatbots and the original authors continued from the same openings (*16, 40*). The other is a public collection of web pages written by people, each reworked by one of 29 chatbots under one set of instructions (*43*). From each chatbot, we took up to 1600 pages, kept those with at least 100 words in both versions (1309 to 1599), and used the first 300 words of each version. These numbers hold for Fig. 3, A and C, table S6, the cosines for single fields, and the fits by half-year with chatbots that reworked web pages. The joint fits of successive changes, the comparison with other samples of abstracts, and the prediction of single words use up to 1600 of all pages that are long enough in both versions (1386 to 1600 per chatbot), and the analysis by kind of instruction uses all of them. Dates of release are those of public availability. Eight of the 29 were run by the makers of the collection as copies reduced to 4 bits, and 20 of the 23 released since August 2025 without a reasoning step (the other three, Claude Opus 5.5, Gemini 3.1 Pro, and Gemini 3.8 Flash, at the setting “low”); model identifiers are given in table S6.

### *Strength of old and new habits*

Let $\mathbf{o}$ and $\mathbf{n}$ be the shifts of an older and a newer chatbot, and let $\mathbf{x}$ be the change of abstracts relative to those of 2021 to mid-2022. We fit $\mathbf{x} = a\,\mathbf{o} + b\,\mathbf{n}$ by least squares over the common words, with weights proportional to the square root of frequency, and call $a$ and $b$ the strengths of the old and the new habits (Fig. 3B). Because both are fitted at once, habits that the two chatbots share (cosine between the shifts of GPT-4o and GPT-5 mini, 0.52; 0.54 with the words of all five fields) are not counted twice. A strength near 0 for the older chatbot therefore means that what sets it apart from the newer one is gone, not that abstracts no longer resemble it. Fitted alone, the habits of GPT-4o fell from 0.14 (0.12 to 0.16) in early 2025 to 0.07 (0.05 to 0.09) in late 2026 on arXiv, from 0.18 (0.16 to 0.22) in late 2025 to 0.13 (0.10 to 0.17) on bioRxiv and medRxiv, and from 0.23 (0.20 to 0.27) to 0.18 (0.14 to 0.23) in PubMed; those of the average of six chatbots of 2024 fell from 0.17 (0.16 to 0.19) in early 2025 to 0.03 (0.02 to 0.06) on arXiv (table S2B). Habits common to both generations have stayed. All products of vectors come from independent halves of the texts and were averaged over 10 to 30 random divisions before $a$ and $b$ were computed (in the fits by half-year with chatbots that reworked web pages, $a$ and $b$ themselves were averaged); a text by a chatbot always fell into the same half as its counterpart by people. Intervals come from at least 40 resamplings of abstracts and of source texts.

We chose GPT-4o (first released in May 2024; the articles come from its version of August 2024) and GPT-5 mini because they come from one developer, continued the same articles, and belong to different generations: In a comparison of 14 chatbots of this developer, GPT-5 broke more sharply with the vocabulary of its predecessors than any other (*12*). A strength measures how far abstracts have moved along the habits of a chatbot, not the share of abstracts that passed through one, because authors may edit what a chatbot writes and because the size of a chatbot’s shift depends on the task. The two shifts together account for 35% (29 to 40%) of the squared length of the change since 2021 in early 2025, for 19% (16 to 23%) in late 2026, and for 14% (12 to 18%) of the step from 2025 to 2026. The rest includes whatever other chatbots, changing topics, and the authors themselves contributed. Even the right chatbot would describe only part of a change, because its habits depend on the task: The shifts of GPT-4o when it writes abstracts and when it continues articles have a cosine of 0.57, so that either describes a third of the squared length of the other. In the past, the same two shifts described 12 to 24% (median, 16%) of the difference between half-years of 2010 to 2018 and the reference, because all common words that drift are likely to be among those that chatbots alter. What marks the turn is therefore not the share described but the size and the opposite course of the two strengths. From 2010 to early 2022, both rose by 0.012 a year. Continued, this trend would give 0.04 in early 2025, against the 0.11 and 0.07 observed. The archive holds the same fit for other pairs. The averages of the six older chatbots that reworked web pages and of the 10 released from August 2025 to May 2026 show the same exchange, with strengths that can exceed 1 (with function words, −0.58 and 1.54 in late 2026). For GPT-4o and GPT-5.4 on web pages, the new habits rose, but with function words alone, the old ones had fallen only from 0.53 in early 2026 to 0.34 (0.24 to 0.42) in late 2026.

Table S2 lists the strengths under other conditions, and fig. S1 shows them by field. With all six chatbots of 2024 and both of 2025 from the same corpus, the exchange is larger: The old habits fell from 0.09 in early 2025 to −0.21 in late 2026, and the new ones rose from 0.12 to 0.36. The strength of the old habits falls below zero, as expected if chatbots in use by then had themselves moved away from them (see “The turn in the papers themselves”). With function words alone, the newer habits of these two groups led from the start (0.07 against 0.03 in early 2024, 0.19 against 0.05 in early 2025). For these groups, what shows the turn is the later rise of the one and fall of the other (to 0.41 and −0.23), not the order in which they arrived. For a fixed mix of subjects, we drew new samples in which each primary category of arXiv has, as far as the number of its abstracts allows, the share that it had from January 2021 to June 2022, with at most 300 abstracts per category (1482 to 1501 abstracts per field and half-year). In autumn 2025, arXiv stopped accepting review articles and position papers in computer science that had not been peer-reviewed (*70*). Without abstracts that mention a survey, a review, an overview, a tutorial, a perspective, a roadmap, or a position paper (6 to 10% per half-year), the strengths in computer science in late 2026 are nearly the same as with them (old habits, −0.06 in both cases; new habits, 0.30 without and 0.31 with them). In PubMed, the old habits peaked later, in the second half of 2025 (0.16), and fell to 0.04 (0.00 to 0.10) by late 2026. With function words alone, the exchange in PubMed had only begun: The old habits stood at 0.05 (0.01 to 0.08), after a peak of 0.09, and the new ones had hardly risen since late 2025 (0.16 after 0.14).

### ***Order by date of release***

The cosine between a shift and a change in abstracts was computed from products of independent halves of both. This removes most of the bias due to sampling noise, although ratios for very small changes can exceed 1. Errors come from 210 resamplings (150 in fig. S2, C and D) of the abstracts and of the source texts, each page or article together with the chatbot’s version of it; the standard error is half the width of the central 68% of the resampled values, and the 95% CI of a single cosine is the estimate ± 1.96 standard errors. The interval of the (Spearman) rank correlation comes from resampling chatbots and their errors; when whole developers are resampled instead, it is 0.42 to 0.88. The ordinary range of this correlation (−0.43 to 0.19) comes from the eight 2-year changes between 2012 and 2021. With function words alone, it is −0.58 to 0.06 and includes the value for 2021 to 2024 (−0.36). Medicine and single fields are shown in table S2A and, for the eight chatbots that continued articles, in fig. S4; all chatbots of the two main sources, period by period, in fig. S6; and preprints of biology and medicine in fig. S2. A version without weights or noise correction gives a rank correlation of 0.79 for the change from 2025 to 2026.

Much of the order is the contrast between the six older chatbots and the rest. Among the 23 released since August 2025, the rank correlation is 0.57; without the six by Anthropic, whose cosines rise from −0.16 to 0.45 within a year, it is 0.27. For the 16 released by May 2026, that is, without the 13 newest, which came too late to shape most abstracts of 2026, it is 0.88. The order among chatbots of one generation is therefore less certain than the difference between generations, on which the strengths rest.

For the 10 chatbots released from August 2025 to May 2026, we fitted their average shift together with that of the six released earlier, as described above. From 2025 to 2026, abstracts moved against the older habits (−0.52; −0.60 to −0.44) and toward the newer ones (0.39; 0.33 to 0.48). The two averages have a cosine of 0.71, which is why the newer chatbots have cosines near zero with the change when each is taken alone. From 2024 to 2025, abstracts had already moved toward the newer habits (0.28; 0.21 to 0.37) but not yet against the older ones (−0.03; −0.10 to 0.03); from 2021 to 2024, they had moved mostly toward the older ones (0.24, against 0.08).

A strength measures resemblance, not influence. As a check, we fitted each of the 23 chatbots released since August 2025 together with the average of the six older ones. For the step from 2021 to 2024, the median strengths of the 10 and of the 13 newest are 0.04 and 0.05; for that from 2024 to 2025, 0.18 and 0.22; and for that from 2025 to 2026, 0.24 and 0.39. The 13 newest chatbots cannot have shaped abstracts of 2025. They receive a positive strength for that step because they share habits with the chatbots before them: The averages of the two earlier groups describe 90% of the squared shift of the 13 newest (strengths, −0.08 for the six and 0.81 for the 10).

### *Instructions given to the 29 chatbots*

The makers of the collection drew the instructions for each page from a fixed list of four kinds (the archive gives it): revising a page (43 instructions; 12,864 pages used); editing parts of it and keeping the rest (26; 11,496); writing a new text that refers to the page, such as a continuation or a text on another topic in the same style (15; 12,767); and translating it into another language and back or recreating it from a description (25; 12,457). About half of the pages of the first two kinds were worked on under two instructions in a row. A few instructions ask the chatbot to sound human or to avoid typical words of artificial intelligence. Because authors mostly ask chatbots to improve a text, we repeated the analysis with the pages for which all instructions ask only for better wording, clarity, argument, order, or length or for an academic, professional, analytical, or objective tone (124 to 199 pages per chatbot; the archive marks these instructions). Table S7 gives the results for each kind and without the pages whose instructions mention artificial intelligence, humans, or detection. This analysis used all pages that we had downloaded (1386 to 1887 per chatbot). The six older chatbots have negative cosines with the change from 2025 to 2026 in every selection. The cosines of the 10 chatbots in between are lower for pages that were only improved (median, −0.10) than for all pages, but their strength in the joint fit is positive in every selection.

### *Same submitters*

The submitter named in the arXiv record was replaced by a hash. For the movement on the scale from people to chatbots (Fig. 4A), one single-version paper from January 2018 to June 2022 and one from July 2025 or later were drawn at random for each of 1500 submitters per field (35,495 submitters have papers of both periods in the same field). For the comparison with earlier years, 1500 submitters per field were drawn anew from those with papers from July 2013 to December 2017 and from January 2018 to June 2022. For the turn (Fig. 4B), we took all submitters with a single-version paper from July 2024 to June 2025 and another from April to October 2026, at most 2500 per field (8947 pairs of papers: computer science, 2500; smaller fields, 1693; mathematics, 2254; physics, 2500). As a submitter can be drawn in more than one field, the pairs belong to 8737 submitters. For 3549 pairs, the submitter also has a paper in the same field from January 2018 to June 2022. Strengths were computed as described above; the two papers of a pair always fell into the same half and were resampled together. The comparison with all abstracts uses samples of abstracts by all submitters from the same three periods, with equal weight for the four fields. The total change, whatever its direction, was measured as in Fig. 2C for 1500 submitters per field and pair of periods. From 2024/2025 to 2026, the change in papers by the same submitters has a cosine of 1.00 (0.97 to 1.02) with that of all abstracts and is 0.84 (0.80 to 0.87) times as long. The submitter need not have written the abstract.

### *Position between people and chatbots*

For Fig. 4, A and C, a logistic regression as above (here with all stretches of 50 words from up to 300 words per article and with equal weight for both sides) was trained to tell the articles continued by the eight chatbots from those continued by people, with up to 1200 abstracts of July 2020 to June 2022 added to the texts by people (for Fig. 4A, without papers of the pairs). For each opening, only the text of one chatbot was used, the eight taking turns (the first 450 openings of the corpus for Fig. 4A, the first 640 for Fig. 4C). The scale therefore rests on what sets the eight, taken together, apart from people. The score of a text is the sum of the weights of its words and pairs of neighboring words divided by its length. One unit is the difference between the average scores of chatbots and of people on openings not used in training (area under the curve, 0.98); zero is the average score of the field’s abstracts of the reference period. The reference period begins in July 2020 here, half a year earlier than in Figs. 2 and 3, to have enough abstracts for the limit described next; on this scale, abstracts of the second half of 2020 stand within 0.07 of those of 2021 to mid-2022. On a scale built from the six chatbots of 2024 alone, abstracts in computer science stopped advancing in 2025 (0.33 in early 2025, 0.29 in late 2026); on one built from the two of 2025, they went on, from 0.38 to 0.74 (all fields in data S1).

### *Limit on the unchanged share*

The limit rests on one premise: Abstracts written as before still follow the word use of their field in mid-2020 to mid-2022. If a share $\pi$ of recent abstracts is drawn from that distribution, then for every threshold $q$, the share of recent abstracts scoring below $q$ is at least $\pi$ times the former share. The smallest ratio of the two shares is therefore an upper limit for $\pi$, as in the estimation of the share of one component in a mixture (*71*). We used thresholds between the 8th and the 64th percentile. To avoid a downward bias, the percentile was chosen on one random half of the texts, and its threshold and the ratio were taken from the other half; we give the average over 200 divisions and, as the 97.5% bound, the 97.5th percentile of these values, with the second half of the recent texts resampled in each. In mixtures of 900 texts, each unchanged with a known probability (5, 10, 20, 30, 50, or 70%; the rest, abstracts of late 2026 or chatbot texts not used in training; computer science, the smaller fields, and physics), this bound was at least as high as that probability in 2151 of 2160 trials and in at least 57 of 60 in every setting. The limit falls when habits change for any reason. To show how far ordinary change lowers it, we computed it in the same way for the four half-years from July 2020 to June 2022 with abstracts from 5 years earlier as the reference (in PubMed, January to June 2016) and give the average: 38% in computer science, 63% in the smaller fields, 79% in mathematics, 91% in physics, and 94% in medicine. The four values vary most in computer science (47, 41, 46, and 19%). The limit also depends on the openings from which the scale is built: With 20 random sets of 640 openings, it lies between 6 and 17% in computer science in late 2026 (97.5% bounds, 19 to 33%). Each of these values is an upper limit under the same premise.

### *Prediction of single words*

A guide is a list of the 300 common words with a number for each, such as the shift of a chatbot. We took the 100 words with the largest absolute values and counted how many changed in the direction of the guide in abstracts (mean change of log frequency over the fields). For the chatbots that continued articles or wrote abstracts, we used all 300 words and the five fields. For the 29 chatbots that reworked web pages and the trends compared with them, we used the 253 words that occur at least 500 times in the pages by people, the four fields of arXiv, and log frequencies centered as in the fits, so that a word counts as rising if it rises more than the 300 common words do on average. The window runs from the first half of 2024 to that of 2025 for GPT-4o and from the first half of 2025 to the second half of 2026 for later chatbots. Chance levels come from 4000 random reassignments of the numbers to the words; they differ from 50 when words mostly rise or mostly fall. As a comparison, the change of abstracts in earlier windows, ending where the window tested begins (one ends in 2021), served as the guide.

$P$ values here and below come from one-sided permutation tests, because each guide or order of release predicts a direction, and are not adjusted for the number of tests; we set no level of significance. They give the share of random reassignments, the observed one included, that do at least as well (for rank correlations with a date, the share of all orders of up to nine chatbots or of 400,000 random ones). GPT-4o foretells 85 words when it writes abstracts for titles and 72 when it continues articles (chance, 53 and 52; $P < 0.001$). GPT-5 mini, relative to people, foretells 67 (chance, 56; $P = 0.01$), but only 60 (chance, 55; $P = 0.17$) when the window begins with the half-year of its release. The difference between GPT-5 mini and GPT-4o on the same articles foretells 64 (chance, 47) and, from the half-year of the release, 67; that between the two chatbots of 2025 and the six of 2024 foretells 75 and 76 (chance, 49; $P < 0.001$). Of the 100 words that most separate GPT-5 mini from GPT-4o, 64 had moved the other way until early 2025; 44 of these then turned. In eight earlier windows (two of them begin without PubMed), the same guide foretells 26 to 52 words. With the 29 chatbots that reworked web pages, the difference between the 10 released from August 2025 to May 2026 and the six released earlier foretells 73 words from early 2025 and 71 from late 2025 (chance, 49 and 50). With only the pages that they were asked to improve, which is how authors mostly use chatbots, it foretells 68 and 64 (chance, 50; $P \leq 0.003$). In the same four fields of arXiv, the trend of the year before foretells 55 and 66 words ($P = 0.15$ and $P < 0.001$): By late 2025, abstracts had begun to turn. (With the words and the five fields used for GPT-5 mini, the two counts are 49 and 52.) Such a trend shares the abstracts of one half-year with the window that it foretells, which lowers the count; with separate halves of these abstracts, it foretells 57 and 66.

Table S4 applies the same rule to the next step. Its guide is the difference between the 13 chatbots released from June to September 2026 and the 10 before them. Of its 100 words, 72 already moved in the direction of the forecast from late 2025 to late 2026. The forecast therefore succeeds only if it beats both chance and the trend of the year before.

### *Words that rose and fell*

For the count of 66 words, each window was given the same number of abstracts per field and half-year (714). The base was the average of the three half-years from January 2021 to June 2022; the peak was the highest and the end the last of the eight half-years from 2023 to 2026. Among words that occur in at least 40 of these abstracts of 2012 to 2026, we counted those with at least two occurrences per 10,000 words at their peak (1024 in this window, 849 to 863 in the earlier ones) that rose and fell by a factor of more than 1.2 and by more than four standard errors each time. The earlier windows began in 2012 (one word, “galaxies”), 2013, 2014, and 2015 (none).

### *Favored words*

Among words of at least four letters that occur at least three times per 100,000 words in abstracts of 2021 to mid-2022 (equal numbers from each of the four fields of arXiv), 228 are at least twice as frequent in abstracts by GPT-4o, Gemma 2 9B, and Llama 3 70B alike as in the abstracts by people in the same benchmark (*72*) (one added to every count). Fourteen of these (“insights,” “leverages,” “findings,” “comprehensive,” “crucial,” “enhancing,” “leveraging,” “particularly,” “enhances,” “significant,” “potential,” “robust,” “novel,” and “enhance”) are on a list that we compiled from studies of excess vocabulary (*13, 18, 73*) and popular lists of words that betray chatbots. The list is not complete: Eight of the other 214, among them “valuable” and “traditional,” occur in a table of 100 adjectives that chatbots favor in peer reviews (*74*). Without them, the others rose to 1.36 times their former frequency and fell back to 1.00 times, as with them (1.37 and 0.99). Because the abstracts by people in the benchmark belong to other papers, some of the 214 name subjects rather than habits (for example, “galaxy” and “neutrino”); without 59 such words, the others rose to 1.42 times and fell back to 0.98 times. The joint frequency of each group was followed in abstracts (four fields of arXiv taken together, equal numbers of abstracts from each). In passages attributed to chatbots (next section), the 14 publicized words stood in 2025 at 4.1 times their level in papers up to 2022 but in 2026 at 0.77 times, and the other 214 at 2.3 and 1.3 times. In speech and comments, the 228 words together changed little: They stood at 1.06 times their level of the 2020 and 2021 terms in court (2024 to 2026 terms) and, in 2025 and 2026, at 0.96 times their level of 2020 to 2022 on television and at 1.03 times in the forum.

### ***Passages of papers***

A public collection (*75*) gives, for 3725 arXiv papers that readers had submitted to the detector Pangram, the text of 316,227 passages (median length, 136 words) with the verdict of the detector. All verdicts date from 6 April to 22 October 2026, so for papers up to March 2026, a change of the detector over time can hardly produce a difference between papers of different years. The passages come from one version of each paper, nearly always the latest at our download, so a text dated early 2025 may have been revised later. The version of the detector is not stated. In an independent test, version 3.3.2 took 1 of 5000 abstracts written by people for chatbot text and labeled 7 to 80% of the abstracts rewritten by each of 23 chatbots as written by people (*12*), so the passages that it attributes to chatbots overrepresent chatbots that it recognizes well. Passages labeled as written with some help from a chatbot were left out, as were those with fewer than 90 words after cleaning or garbled by formulas or tables; at most the first 260 words of a passage were used. To limit the size of the files, the working copy holds all remaining passages attributed to chatbots but only 35%, drawn at random, of those attributed to people in papers since 2023 (the first two passages of a paper always). Shares of a paper attributed to chatbots were computed from all passages; those labeled as written with some help count in the length of the paper but not in the share. Of the 570 papers of mid-2026 without a passage attributed to chatbots (fig. S3C), 106 contain text labeled as written with some help (median, 3% of their words). The four lowest rows of fig. S6 rest on passages attributed to chatbots in 304 papers of 2025 and 1681 of 2026 and on passages attributed to people in 123 papers up to 2022, 766 of 2025, and 2491 of 2026, with at most 25 passages of each kind per paper.

The old habits of fig. S3A are the shift of 1478 passages attributed to chatbots in 165 papers of January to July 2025, and the new habits are the shift of 16,645 such passages in 1379 papers of May to October 2026, both relative to 6818 passages attributed to people in 123 papers of 2015 to 2022. All passages of one paper fell into the same half and were resampled together, and strengths in abstracts were fitted as for GPT-4o and GPT-5 mini. Passages and abstracts come from different papers with few exceptions: 4 of the 165 and 97 of the 1379 papers are also in our half-yearly or monthly samples of abstracts.

For fig. S3B, up to 450 single-version abstracts per field of arXiv and month from January 2022 to October 2026 (103,204 in all; the archive lists them), which also served for the quarters of fig. S3A, were scored by a classifier of the kind described above that sees only function words and tells passages attributed to chatbots in papers of May to October 2026 from those of January to July 2025 (area under the curve on unseen papers, 0.79). Papers were divided into five parts, and five classifiers were trained, each without one part. Passages of papers used in training were scored by the classifier that had not seen the paper; abstracts and all other passages were scored by the average of the five. CIs in the figure are ±1.96 standard errors of the mean over abstracts or papers, with the five classifiers held fixed; those of the slopes given in the supplementary text come from resampling papers. Up to eight passages of each kind were used per paper. Scores are expressed in units of the gap between the two sides on unseen papers.

For fig. S3C, the abstract of each checked paper was compared with the rest of the paper. Passages that contain part of the abstract (at least 2% of its sequences of five words) and the first two passages of each paper counted neither for the share of words attributed to chatbots nor for the habits. All texts of one paper were placed in the same random half, and only products of different halves were used, so habits and abstracts never came from the same paper. We used papers with at least 500 words in the remaining passages and weighted the groups to the same months and fields (weights of at most 5); the reference was abstracts of 2020 to mid-2022 in the same mix of fields. Of the papers of January to July 2025, only nine had more than half of their text attributed to chatbots, so all papers with chatbot passages form one group.

### *Speech and comments on the same scale*

To compare speech with abstracts, we measured the strength of the habits of GPT-4o and GPT-5 mini in speech as in abstracts (table S2D). The shifts come from the parts of the Human-AI Parallel corpus closest to each record: spoken transcripts for the court (1721 openings), spoken transcripts and news for television (3040), and blogs and spoken transcripts for the forum (3244). Within each term, year, or month, all texts of one speaker, program, or user fell into the same half and were resampled together. Resampling does not cover the scatter between ordinary years. We estimated it as the residual spread of the yearly strengths of 2010 to 2022 around a straight line (function words: court, 0.019; television, 0.032) and combined it, averaged over the years compared, with the errors from resampling; the 95% CIs for 2025 and 2026 then end at 0.07 in court and at 0.04 on television. With this scatter, the 95% intervals extend by 0.05 to either side of the estimate in court, by 0.07 on television, and by 0.02 in the forum, so smaller changes would go unnoticed; abstracts have reached 0.27. Differences between single terms of the court are of the same size: In the 2023 term, the strength of the new habits was 0.07 (0.04 to 0.10), before GPT-5 mini existed.

### *Use of artificial intelligence*

Under the direction of the authors, Claude Code with Claude Opus 5.6 (Anthropic) was used in December 2026 for writing and running the programs for data preparation, analysis, and figures, for checking the results, and for preparing the text. Claude Haiku 5.5, Sonnet 5.6, and Opus 5.6 wrote continuations of speeches and abstracts, which are objects of study. The figures are plots of the data drawn by matplotlib programs; no image generator was used. The authors initiated and directed the study, set its scope, guided the analysis and the writing, and finalized the scientific interpretation; they checked the code, the numerical results, and the cited sources, and take full responsibility for the content.

### *Ethics*

The study uses published texts and public records only. Papers by the same submitter were linked through the name given in the public arXiv record, and comments by the same forum user through the public user name; both were replaced by hashes, results are reported for groups, and no private person is identified. The study involved no contact with people and no private data; the approval of an ethics board was not sought.

## Supplementary Text

### *Which came first*

Chatbots learn from recent texts, including abstracts that earlier chatbots helped write, so a match between abstracts and a new chatbot does not by itself show which came first. Five observations speak for chatbots leading. (i) According to their developer, the knowledge of GPT-4o reaches to October 2023 and that of GPT-5 mini to May 2024 (*41*). In the first half of 2024, the habits of GPT-5 mini were absent from abstracts of arXiv (0.00; 95% CI, −0.02 to 0.02) and of bioRxiv and medRxiv (0.00; −0.04 to 0.04). With function words alone, they stood at 0.02 (0.01 to 0.04) on arXiv, as much as the trend before 2022 leads one to expect. (ii) The new habits rose while the old ones first held and then fell, as expected if one generation of tools replaces another. (iii) The difference between newer and older chatbots foretells which single words turn. Earlier trends of abstracts do not foretell this from early 2025 (44 to 52 of 100 words in the five fields and 49 to 57 in the four fields of arXiv, depending on the trend and the calculation; chance, 50); from late 2025, when the turn had begun, they foretell 66 in the four fields of arXiv and 52 to 57 in all five fields. (iv) Newer habits existed in chatbots before they became common in abstracts. We fitted each of the 29 chatbots with the averages of the six older and of the 10 newer ones, always without the chatbot itself. GPT-4.1 mini, released in April 2025 with knowledge up to June 2024, already stands at 0.63 (0.45 to 0.81) for the newer habits beside 0.52 (0.36 to 0.72) for the older ones, whereas the five others released before August 2025 stand at −0.32 to 0.20 for the newer ones. Of the 23 released later, all but GPT-5.6 Luna carry more of the newer habits than of the older ones. (v) For 17 of the 29 chatbots, the developer gives the month up to which the chatbot was trained or has knowledge (table S6; for Gemini 3.1 Pro, that of Gemini 3 Pro, on which it is based). For 11 of these (five released before August 2025 and six later, by four developers), the date is no later than August 2025, so by these statements they have not learned from abstracts of 2026. The later this date, the better the chatbot matches the change from 2025 to 2026 (rank correlation, 0.75; one-sided $P = 0.006$; with function words alone, 0.85; $P < 0.001$). Ordered by date of release, the same 11 give 0.90 ($P < 0.001$; function words, 0.64; $P = 0.02$). For two of them, Claude Haiku 4.5 and Opus 4.5, the developer’s transparency report gives earlier dates (February and May 2025); with these, the first value is 0.79. Without Gemini 3.1 Pro, the order by stated date gives 0.78 and that by release 0.87. For all 17, the rank correlation is 0.89. The nine chatbots released before 2026, which cannot have seen abstracts of that year whatever their developers state, show the order by date of release as well (0.73; one-sided $P = 0.016$).

Three observations limit the inference. The habits of GPT-5 mini stood at 0.04 (0.02 to 0.06) in abstracts of the first quarter of 2025 and at 0.08 (0.07 to 0.11) in those of the second (function words, 0.07 and 0.12), before its release in August 2025. GPT-4.1 mini, and perhaps other chatbots of that spring that are not in our collections, can account for part of this rise; the ordinary trend accounts for 0.04. The habits of GPT-4o, released in May 2024, likewise stood at 0.06 in abstracts of late 2023, because GPT-3.5 and other chatbots before it shared them. Each of the two thus stands for a generation, not for the uptake of one product. Because they share habits with the chatbots in use at the time, chatbots of 2026 also match the change from 2024 to 2025, which they cannot have caused (average cosine, 0.46 for the 13 released since June 2026, 0.51 for the 10 before them, and 0.33 for the six released before August 2025); the rank correlation with date of release for that step is 0.30 (−0.14 to 0.59). And the closest single matches with the last step come from chatbots that were released when nearly all of the abstracts had been written and may have learned from them (fig. S4). For these reasons, the main text rests the claim on the strengths of successive generations, not on the closest match.

### *Instructions to avoid the wording of chatbots*

Authors may tell a chatbot not to sound like one, and such an instruction could move words that nobody has publicized. The collection of web pages allows a test. One of its instructions asks for a new text in the style of a page and adds that the chatbot should vary the length of its sentences and “remove all common AI buzzwords such as ‘tapestry’, ‘delve’, or ‘testament’,” so that the text sounds like one by a human. We compared the shift of the 29 chatbots on the 847 pages with this instruction with their shift on 11,063 pages for which they also had to write a new text, but without any mention of artificial intelligence or humans. Texts written under this instruction differ strongly from the others: The difference is 0.84 times as large as the shift itself (95% CI, 0.59 to 1.05) and leads partly back toward people (cosine with the shift, −0.38; −0.57 to −0.23). It hardly leads where abstracts went from 2025 to 2026 (cosine, 0.12; −0.02 to 0.30). Fitted together with the habits of older and newer chatbots, it has a strength near zero for this step (0.02; −0.13 to 0.18), and the strength of the newer habits stays at 0.39 (0.30 to 0.54).

### *The turn in the papers themselves*

The evidence in this section rests on a commercial detector whose errors differ from chatbot to chatbot, so the main text does not rely on it. Between April and October 2026, the detector Pangram (*76*) scored 3725 reader-chosen arXiv papers passage by passage (*75*). It rarely mistakes people for chatbots (*12, 77*): In papers up to 2022, it attributes 3 of 11,615 passages to chatbots. The passages that it attributes to chatbots in early 2025 (here January to July) and in mid-2026 (May to October) show which habits reached papers (fig. S3A). Abstracts took up the habits of early 2025 to a strength of 0.27 by that spring (95% CI, 0.18 to 0.36) and by October 2026 had lost what set these apart (−0.16; −0.25 to −0.09). Those of mid-2026 were still absent in the summer of 2025 (−0.01; −0.05 to 0.04), when GPT-5 was released, and reached 0.46 (0.41 to 0.52) by October 2026. Together, the two shifts describe 66% of the squared change of abstracts from 2025 to 2026 (58 to 74%), against 14% for GPT-4o and GPT-5 mini, which stand for many chatbots and wrote other kinds of texts. The exchange appears in each field of arXiv, on bioRxiv and medRxiv, and between two papers by the same submitter; in PubMed, the new habits had begun to rise, and the old ones had not yet fallen (data S1).

The chatbot passages of mid-2026 have left the habits of 2024 farther behind than the chatbots of 2025 that continued academic articles had: They stand at −0.32 (−0.39 to −0.26) on the average of the six chatbots of 2024, where those of 2025 stand at 0, and at 0.35 (0.28 to 0.43) on that of the two of 2025. Abstracts that follow them should therefore end below zero on the habits of 2024, as they did. Month by month, abstracts moved along the path of these passages (fig. S3B). From 2025 to October 2026, passages attributed to chatbots moved by 0.81 per year (0.76 to 0.85) and those attributed to people by 0.44 (0.42 to 0.46). The movement remains when passages are compared only with others whose verdicts date from the same month, which allows for changes of the detector [0.75 (0.70 to 0.81) and 0.43 (0.40 to 0.45)]. Two further classifiers, which also see only function words, show the turn without a joint fit (data S1): Along the direction from people’s abstracts to those that GPT-4o, Gemma 2 9B, and Llama 3 70B wrote for titles of papers, abstracts advanced by 0.17 until mid-2025 and had lost 72% of this by October 2026 (47% with the 300 commonest words); along that from passages of papers up to 2022 to chatbot passages of May to October 2026, they went on advancing, to 0.51.

The turn also follows the use of chatbots from paper to paper (fig. S3C). In papers of mid-2026, the strength of the new habits in the abstract was 0.42 (0.34 to 0.50) if the detector attributed no passage to a chatbot, 0.67 (0.56 to 0.73) if it attributed up to half of the text, and 0.99 (0.85 to 1.12) if it attributed more; passages containing the abstract itself were left out. Papers with a single version give nearly the same values (0.41, 0.67, and 0.99 for the three groups). In papers of early 2025, these habits were absent, whereas the old ones stood at 0.62 (0.47 to 0.89) in the abstracts of papers with chatbot passages and at 0.16 (0.06 to 0.31) in the others; with function words alone, the difference between them is only 0.17 (−0.03 to 0.38). The gradient of 2026 appears for habits as measured in papers; on the scale of GPT-5 mini, the three groups hardly differ with all 300 words (0.26 to 0.33), whereas with function words alone, abstracts of papers with chatbot passages stand higher than the others [0.39 against 0.27; difference, 0.11 (0.04 to 0.18)].

How much of the change comes straight from chatbots is less certain, because papers in whose bodies the detector found no chatbot passage joined the turn. Passages attributed to people describe the change of abstracts from 2025 to 2026 as well as those attributed to chatbots do (72 against 66%). From early 2025 to mid-2026, they moved in the same direction as passages attributed to chatbots: along it, 0.62 times as far (0.53 to 0.73) in papers that also contain such passages (164 of early 2025 and 1356 of mid-2026), and 0.31 times as far (0.25 to 0.39) in the others (293 and 661). What separates the two kinds of passages within the same months still describes 43% (31 to 58%) of the step from 2025 to 2026, but only 2% (0 to 8%) of that from 2024 to 2025. Some passages attributed to people had probably passed through a chatbot: Depending on the chatbot, the detector misses 7 to 80% of rewritten abstracts (*12*). Authors may also have adopted chatbot wording themselves, as people do after a short conversation with one (*25*). The texts alone cannot separate the two.

### *Shifts on other tasks*

The shift of a chatbot depends on the task it is given. We therefore also measured shifts on two other tasks. ChatGPT 3.5, GPT-4, Mixtral 8x7B, Gemma 7B, Llama 3 8B and 70B, GPT-4o, and Gemma 2 9B wrote abstracts for the titles of arXiv papers in a public benchmark (*72*) (1000 abstracts per chatbot, 947 for Mixtral 8x7B, compared with abstracts by people from the same benchmark, which belong to other papers). The benchmark also contains abstracts that four early language models (BLOOMZ, Cohere, Dolly, and text-davinci-003) wrote for titles; we do not count these models among the chatbots (the archive gives their results). Three chatbots continued 40 to 200 abstracts of 2019 to 2021 from their first 60 words; they were released on 7 October 2026 (Claude Haiku 5.5) and in December 2026 (Claude Sonnet 5.6 and Opus 5.6), too late to have shaped more than the last of the abstracts studied here. From 2025 to 2026, abstracts moved away from the eight earlier chatbots (−0.32 to −0.12, five fields together) and in the direction of the three later ones (0.50 to 0.62; fig. S4). GPT-4o has partly similar shifts when it writes abstracts and when it continues articles (cosine, 0.57), and the shifts of most chatbots resemble one another (data S1). Continued abstracts by Claude Haiku 5.5, Opus 5.6, and Sonnet 5.6 differ from the originals by $d' = 2.29$, 1.68, and 1.26 (80, 40, and 200 texts; Fig. 1A). Abstracts that six of the chatbots of 2023 and 2024 (all but Gemma 7B and Llama 3 8B; 700 texts each) wrote for titles differ from those by people by 2.3 to 3.9. Part of the difference between the two sets comes from the task, because a chatbot that continues an abstract has seen its opening.

### *Marker words as gauges of chatbot use*

The share of abstracts with at least one word from a list of markers, minus the share expected without chatbots, gives a lower bound for the share of abstracts processed by a chatbot (*18*). The gauge depends on the list. With the 14 publicized words above, the share in computer science rose from 45% in 2021 to 74% in early 2025 and fell to 27% in late 2026. With the 10 common words proposed for biomedical abstracts (*18*), the share in computer science still stood, in late 2026, 27 percentage points above its level of mid-2020 to mid-2022, because the list contains words such as “within” that newer chatbots favor as well. Another study found the same with two fixed lists: The share of arXiv abstracts with one of 12 words publicized by 2024 fell to 3.0% by 2026, whereas that with one of 12 newer words rose from 1.9 to 12.4% (*30*).

### *Web pages*

In random samples of English web pages, the distance from pages of January 2021 to October 2022 grew to 0.19 by the first half of 2026 and stood at 0.17 in July and August (Fig. 2B). By then, the detector attributed a quarter of the pages to chatbots. Part of this growth may come from the change of source in July 2025 (see “Records of speech and print”). Pages attributed to chatbots in 2026 stood at 1.26, whereas pages attributed to people stayed within 0.10 of the reference, before and after the change of source. This is so in part by construction, because a text that had moved toward chatbots would be less likely to pass for human. The shift of chatbot pages from pages by people was computed within page formats. Its change from 2024 to 2026 has a cosine of 0.05 with the change in abstracts (five fields together, with their 300 commonest words) from 2021 to 2023, 0.06 with that from 2023 to 2024, 0.72 with that from 2024 to 2025, and 0.56 with that from 2025 to 2026 (standard errors, 0.06 to 0.09).

### *Chatbots continuing speeches*

Claude Haiku 5.5 continued 72 speeches in each of four languages from an opening of 200 to 300 words (in Japanese, 600 characters), and Claude Opus 5.6 continued 48 speeches in English. The speeches date from before the release of ChatGPT. The continuations were compared with the originals (fig. S7). The request, for speeches and abstracts alike, was to write on from where the text breaks off, in the same style, tone, and diction. Distances are converted into years by the clock of the same record. Figure S8 shows how distance grows with time and which choices of sampling matter.

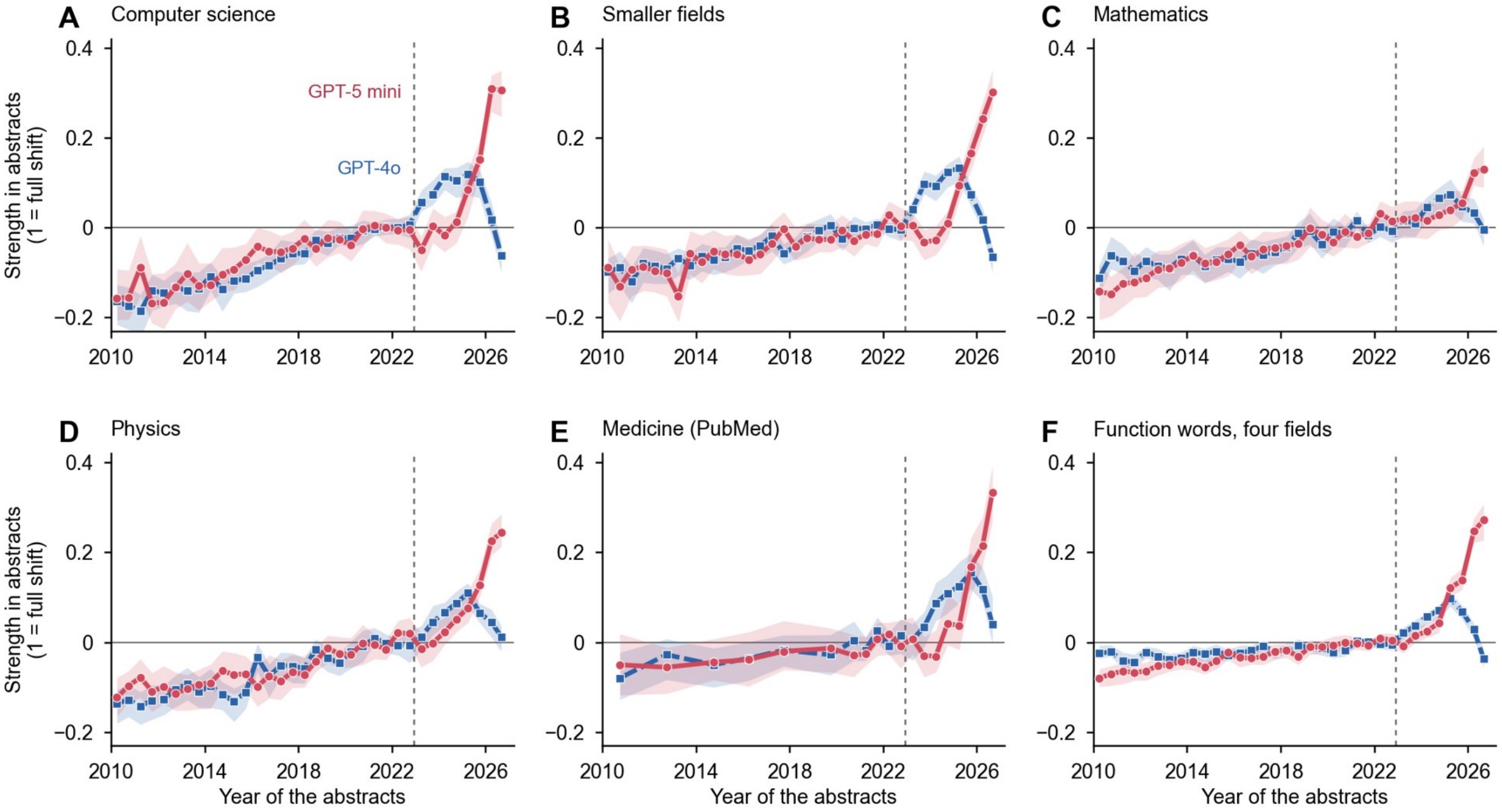

**Fig. S1. Habits of an older and a newer chatbot in abstracts, field by field.** Strength of the habits of GPT-4o (squares) and GPT-5 mini (circles), as in Fig. 3B, in computer science **(A)**, the smaller fields **(B)**, mathematics **(C)**, physics **(D)**, and medicine **(E)**, and in the mean of four fields of arXiv with the 121 function words only **(F)**. 0, abstracts of 2021 to mid-2022; 1, the full shift of the chatbot. Bands, 95% CIs. Dashed vertical lines mark the release of ChatGPT.

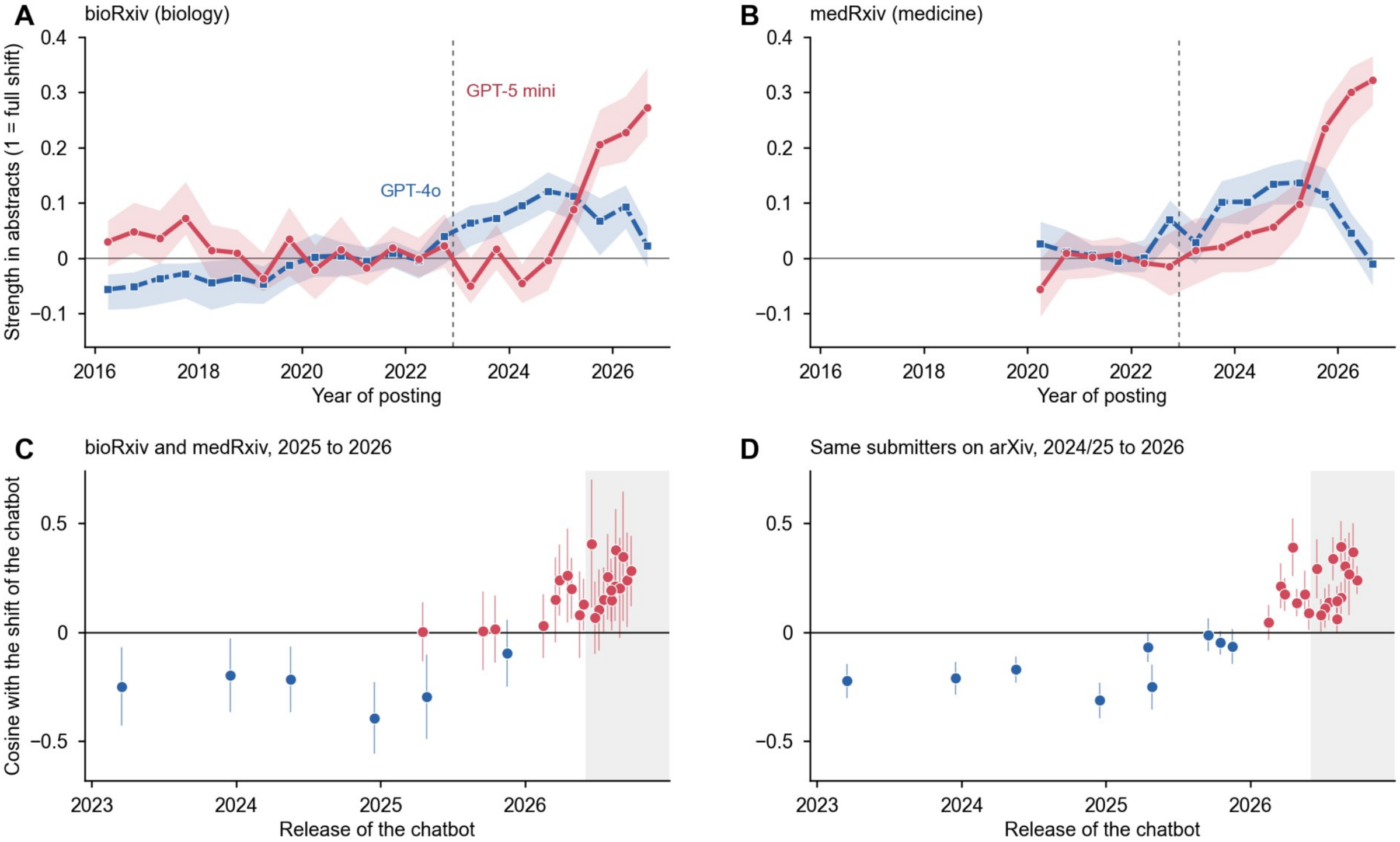

**Fig. S2. The turn in preprints of biology and medicine and among the same submitters. (A and B)** Strength of the habits of GPT-4o (squares) and GPT-5 mini (circles), as in Fig. 3B, in abstracts at their first posting on bioRxiv (A; 19,800 abstracts) and medRxiv (B; 9825 abstracts). Bands, 95% CIs; dashed vertical lines, release of ChatGPT. **(C and D)** Cosine between the shift of each of the 29 chatbots and a change in abstracts, by date of release, as in Fig. 3C. (C) bioRxiv and medRxiv, 2025 to 2026. (D) Two papers by the same submitter, one of mid-2024 to mid-2025 and one of April to October 2026 (8947 pairs of papers in four fields of arXiv). Red, toward the chatbot; blue, away from it; bars, 95% CIs; gray area, released since June 2026.

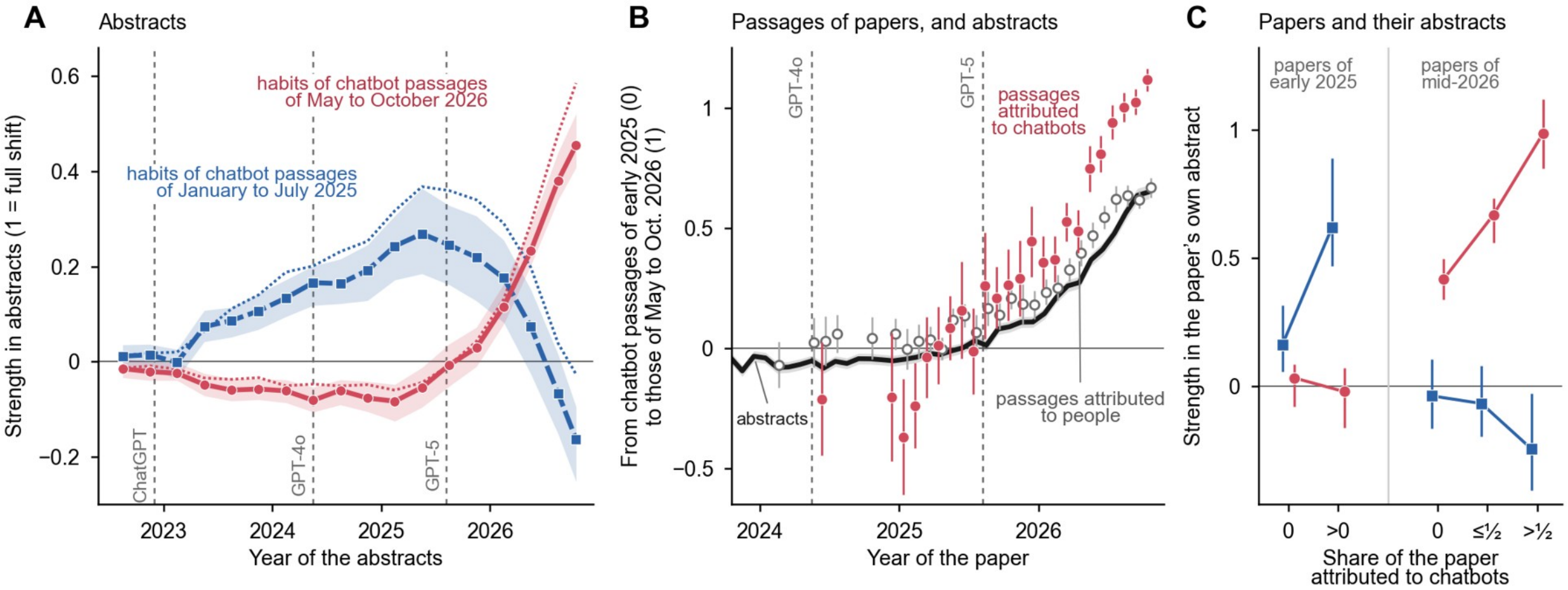

**Fig. S3. The turn in the papers themselves.** **(A)** Strength in abstracts, by quarter (last, October 2026), of the habits of passages that a detector attributes to chatbots in papers of January to July 2025 (squares) and of May to October 2026 (circles), fitted together; 0, abstracts of 2021 to mid-2022; 1, full shift. Dotted lines, function words; vertical dashed lines, releases. **(B)** Passages attributed to chatbots (filled circles) or people (open circles; relative to 2023 and 2024) and abstracts (line; relative to January to October 2022) on the scale from chatbot passages of January to July 2025 (0) to those of May to October 2026 (1), function words only. Months with fewer than five papers (chatbots) or 20 (people) are not drawn. **(C)** Strengths and symbols as in (A) (0, abstracts of 2020 to mid-2022) in the abstracts of the checked papers, by the share of the rest of the paper attributed to chatbots: none or any (273 and 178 papers of January to July 2025) and none, up to half, or more than half (570, 1173, and 244 of May to October 2026). Bands and bars, 95% CIs; abstracts in (A) and (B), mean of four arXiv fields.

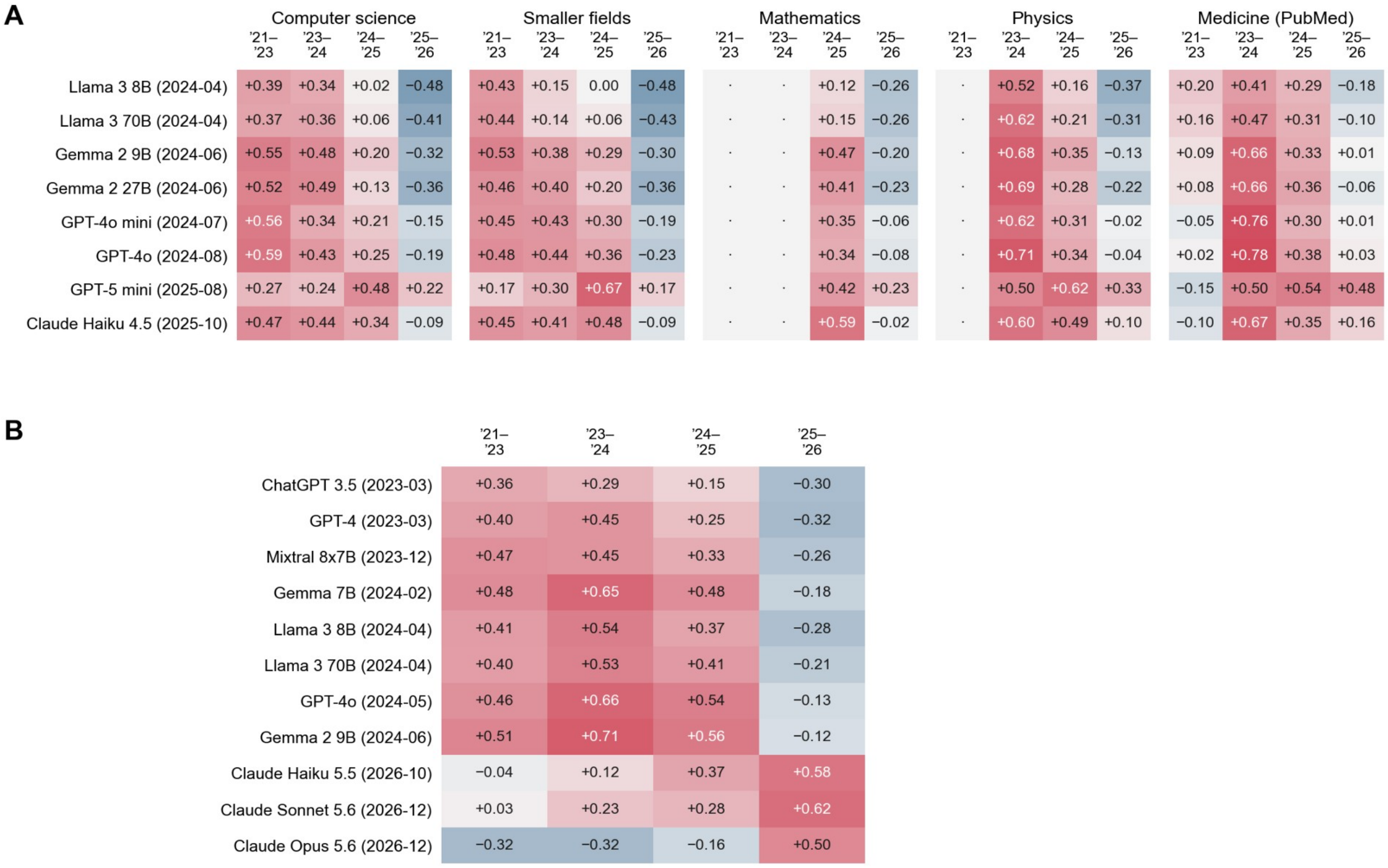

**A**

| | Computer science | | | | Smaller fields | | | | Mathematics | | | | Physics | | | | Medicine (PubMed) | | | |
|---|---|---|---|---|---|---|---|---|---|---|---|---|---|---|---|---|---|---|---|---|
| | ’21–’23 | ’23–’24 | ’24–’25 | ’25–’26 | ’21–’23 | ’23–’24 | ’24–’25 | ’25–’26 | ’21–’23 | ’23–’24 | ’24–’25 | ’25–’26 | ’21–’23 | ’23–’24 | ’24–’25 | ’25–’26 | ’21–’23 | ’23–’24 | ’24–’25 | ’25–’26 |
| Llama 3 8B (2024-04) | +0.39 | +0.34 | +0.02 | −0.48 | +0.43 | +0.15 | 0.00 | −0.48 | · | · | +0.12 | −0.26 | · | +0.52 | +0.16 | −0.37 | +0.20 | +0.41 | +0.29 | −0.18 |
| Llama 3 70B (2024-04) | +0.37 | +0.36 | +0.06 | −0.41 | +0.44 | +0.14 | +0.06 | −0.43 | · | · | +0.15 | −0.26 | · | +0.62 | +0.21 | −0.31 | +0.16 | +0.47 | +0.31 | −0.10 |
| Gemma 2 9B (2024-06) | +0.55 | +0.48 | +0.20 | −0.32 | +0.53 | +0.38 | +0.29 | −0.30 | · | · | +0.47 | −0.20 | · | +0.68 | +0.35 | −0.13 | +0.09 | +0.66 | +0.33 | +0.01 |
| Gemma 2 27B (2024-06) | +0.52 | +0.49 | +0.13 | −0.36 | +0.46 | +0.40 | +0.20 | −0.36 | · | · | +0.41 | −0.23 | · | +0.69 | +0.28 | −0.22 | +0.08 | +0.66 | +0.36 | −0.06 |
| GPT-4o mini (2024-07) | +0.56 | +0.34 | +0.21 | −0.15 | +0.45 | +0.43 | +0.30 | −0.19 | · | · | +0.35 | −0.06 | · | +0.62 | +0.31 | −0.02 | −0.05 | +0.76 | +0.30 | +0.01 |
| GPT-4o (2024-08) | +0.59 | +0.43 | +0.25 | −0.19 | +0.48 | +0.44 | +0.36 | −0.23 | · | · | +0.34 | −0.08 | · | +0.71 | +0.34 | −0.04 | +0.02 | +0.78 | +0.38 | +0.03 |
| GPT-5 mini (2025-08) | +0.27 | +0.24 | +0.48 | +0.22 | +0.17 | +0.30 | +0.67 | +0.17 | · | · | +0.42 | +0.23 | · | +0.50 | +0.62 | +0.33 | −0.15 | +0.50 | +0.54 | +0.48 |
| Claude Haiku 4.5 (2025-10) | +0.47 | +0.44 | +0.34 | −0.09 | +0.45 | +0.41 | +0.48 | −0.09 | · | · | +0.59 | −0.02 | · | +0.60 | +0.49 | +0.10 | −0.10 | +0.67 | +0.35 | +0.16 |

**B**

| | ’21–’23 | ’23–’24 | ’24–’25 | ’25–’26 |
|---|---|---|---|---|
| ChatGPT 3.5 (2023-03) | +0.36 | +0.29 | +0.15 | −0.30 |
| GPT-4 (2023-03) | +0.40 | +0.45 | +0.25 | −0.32 |
| Mixtral 8x7B (2023-12) | +0.47 | +0.45 | +0.33 | −0.26 |
| Gemma 7B (2024-02) | +0.48 | +0.65 | +0.48 | −0.18 |
| Llama 3 8B (2024-04) | +0.41 | +0.54 | +0.37 | −0.28 |
| Llama 3 70B (2024-04) | +0.40 | +0.53 | +0.41 | −0.21 |
| GPT-4o (2024-05) | +0.46 | +0.66 | +0.54 | −0.13 |
| Gemma 2 9B (2024-06) | +0.51 | +0.71 | +0.56 | −0.12 |
| Claude Haiku 5.5 (2026-10) | −0.04 | +0.12 | +0.37 | +0.58 |
| Claude Sonnet 5.6 (2026-12) | +0.03 | +0.23 | +0.28 | +0.62 |
| Claude Opus 5.6 (2026-12) | −0.32 | −0.32 | −0.16 | +0.50 |

**Fig. S4. The turn in each field, and on other tasks. (A)** Cosine between the change in abstracts and the shift made by eight chatbots given the same task (continuing academic articles), field by field; red, positive; blue, negative. A dot marks changes too small to have a direction (size below 0.05). **(B)** The same for chatbots that wrote abstracts for the titles of arXiv papers (ChatGPT 3.5 to Gemma 2 9B) or continued abstracts (the three latest), five fields together. The three latest chatbots were released too late to have shaped more than the last of these abstracts and were trained on texts up to June 2026 (Claude Haiku 5.5) or October 2026 (Claude Sonnet 5.6 and Opus 5.6). Standard errors for (B) are given in data S1.

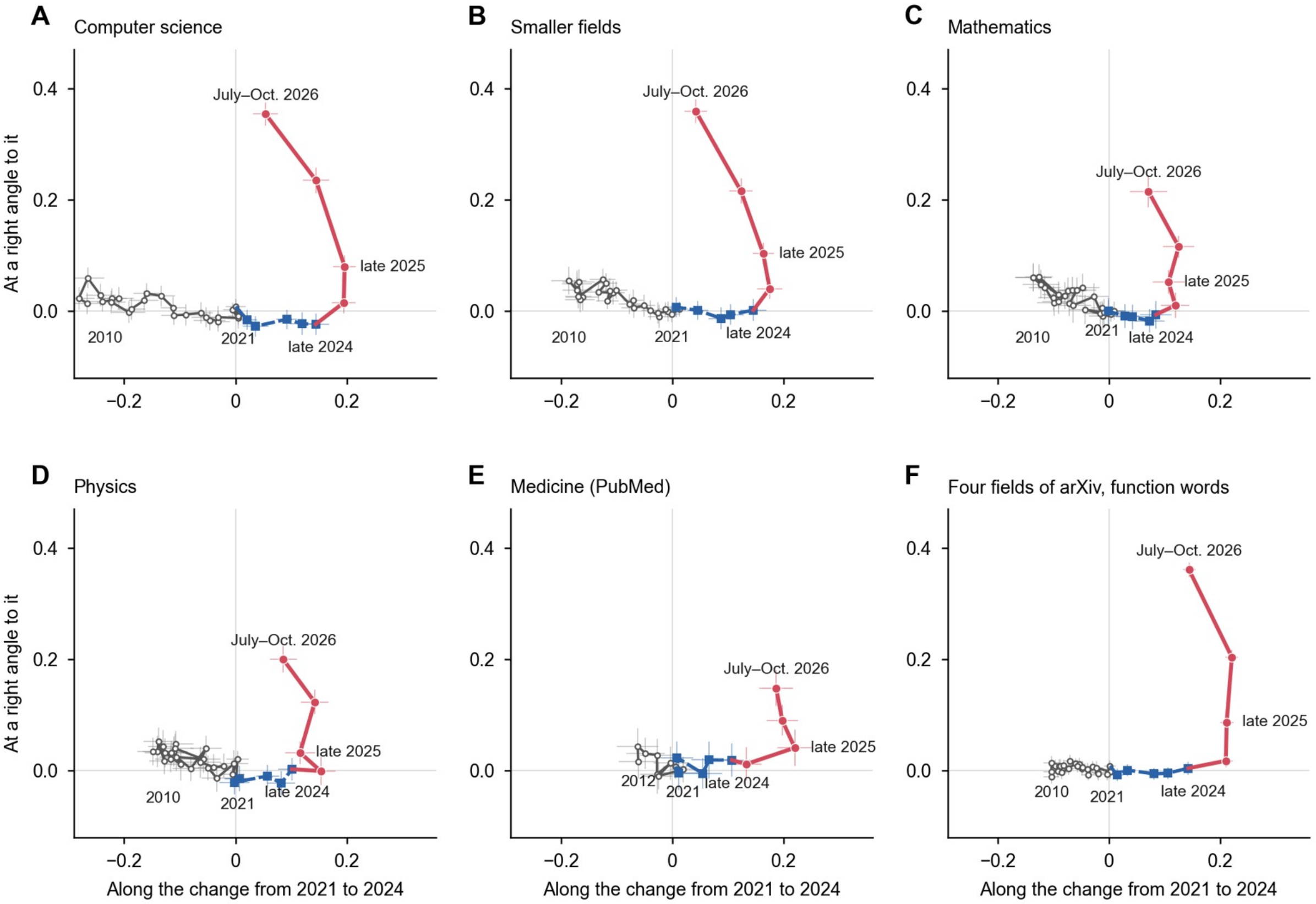

**Fig. S5. The route of abstracts, field by field and with function words.** **(A to E)** As in Fig. 3A, for each field by itself, on axes computed from the other fields. Gray, until mid-2022; dashed blue, to late 2024; red, since 2025. **(F)** Mean of the four fields of arXiv, with the 121 function words only. Each point is one half-year; bars, 95% CIs.

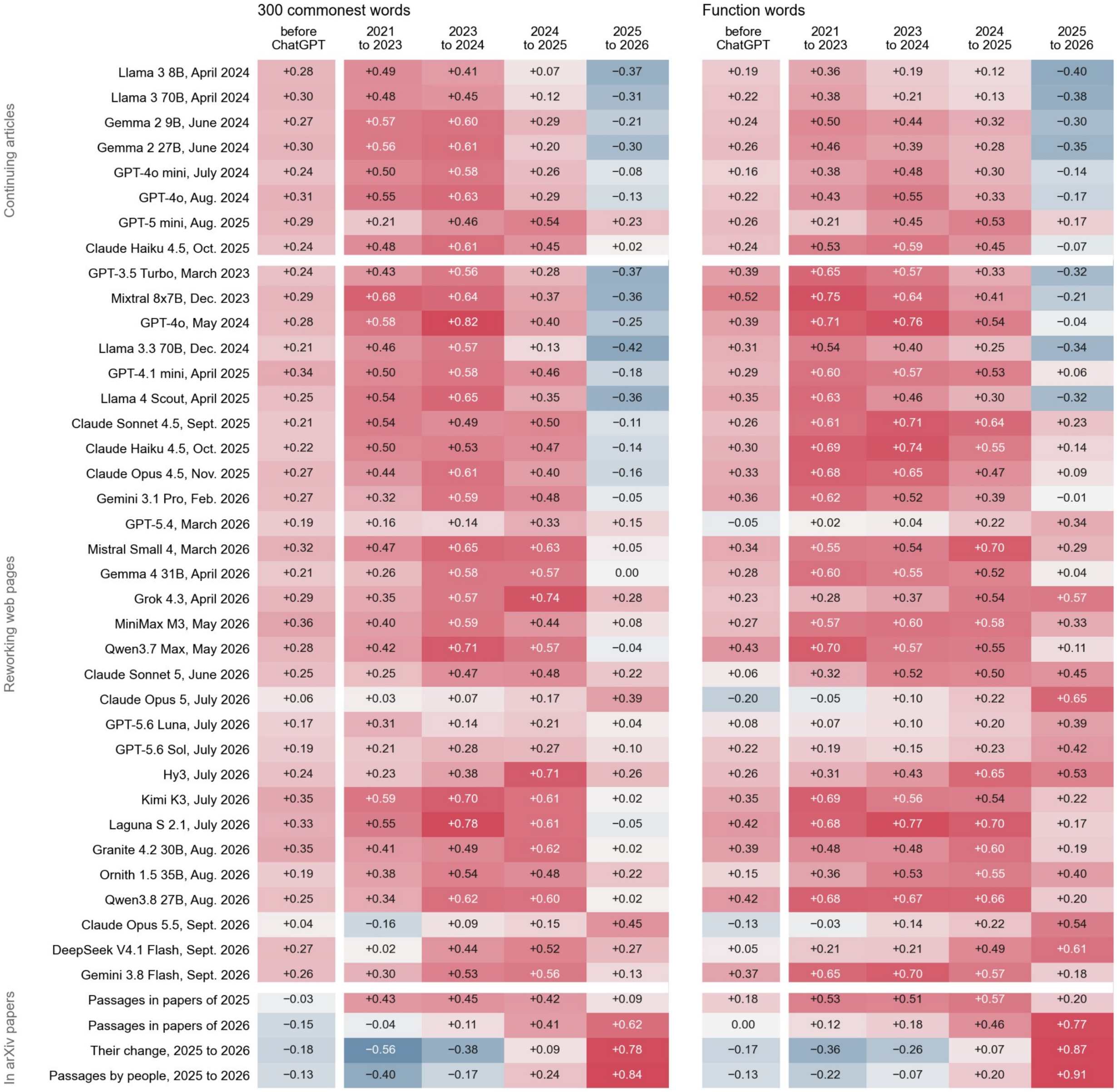

| | | 300 commonest words | | | | | Function words | | | | |
|---|---|---|---|---|---|---|---|---|---|---|---|
| | | before ChatGPT | 2021 to 2023 | 2023 to 2024 | 2024 to 2025 | 2025 to 2026 | before ChatGPT | 2021 to 2023 | 2023 to 2024 | 2024 to 2025 | 2025 to 2026 |
| Continuing articles | Llama 3 8B, April 2024 | +0.28 | +0.49 | +0.41 | +0.07 | −0.37 | +0.19 | +0.36 | +0.19 | +0.12 | −0.40 |
| | Llama 3 70B, April 2024 | +0.30 | +0.48 | +0.45 | +0.12 | −0.31 | +0.22 | +0.38 | +0.21 | +0.13 | −0.38 |
| | Gemma 2 9B, June 2024 | +0.27 | +0.57 | +0.60 | +0.29 | −0.21 | +0.24 | +0.50 | +0.44 | +0.32 | −0.30 |
| | Gemma 2 27B, June 2024 | +0.30 | +0.56 | +0.61 | +0.20 | −0.30 | +0.26 | +0.46 | +0.39 | +0.28 | −0.35 |
| | GPT-4o mini, July 2024 | +0.24 | +0.50 | +0.58 | +0.26 | −0.08 | +0.16 | +0.38 | +0.48 | +0.30 | −0.14 |
| | GPT-4o, Aug. 2024 | +0.31 | +0.55 | +0.63 | +0.29 | −0.13 | +0.22 | +0.43 | +0.55 | +0.33 | −0.17 |
| | GPT-5 mini, Aug. 2025 | +0.29 | +0.21 | +0.46 | +0.54 | +0.23 | +0.26 | +0.21 | +0.45 | +0.53 | +0.17 |
| | Claude Haiku 4.5, Oct. 2025 | +0.24 | +0.48 | +0.61 | +0.45 | +0.02 | +0.24 | +0.53 | +0.59 | +0.45 | −0.07 |
| Reworking web pages | GPT-3.5 Turbo, March 2023 | +0.24 | +0.43 | +0.56 | +0.28 | −0.37 | +0.39 | +0.65 | +0.57 | +0.33 | −0.32 |
| | Mixtral 8x7B, Dec. 2023 | +0.29 | +0.68 | +0.64 | +0.37 | −0.36 | +0.52 | +0.75 | +0.64 | +0.41 | −0.21 |
| | GPT-4o, May 2024 | +0.28 | +0.58 | +0.82 | +0.40 | −0.25 | +0.39 | +0.71 | +0.76 | +0.54 | −0.04 |
| | Llama 3.3 70B, Dec. 2024 | +0.21 | +0.46 | +0.57 | +0.13 | −0.42 | +0.31 | +0.54 | +0.40 | +0.25 | −0.34 |
| | GPT-4.1 mini, April 2025 | +0.34 | +0.50 | +0.58 | +0.46 | −0.18 | +0.29 | +0.60 | +0.57 | +0.53 | +0.06 |
| | Llama 4 Scout, April 2025 | +0.25 | +0.54 | +0.65 | +0.35 | −0.36 | +0.35 | +0.63 | +0.46 | +0.30 | −0.32 |
| | Claude Sonnet 4.5, Sept. 2025 | +0.21 | +0.54 | +0.49 | +0.50 | −0.11 | +0.26 | +0.61 | +0.71 | +0.64 | +0.23 |
| | Claude Haiku 4.5, Oct. 2025 | +0.22 | +0.50 | +0.53 | +0.47 | −0.14 | +0.30 | +0.69 | +0.74 | +0.55 | +0.14 |
| | Claude Opus 4.5, Nov. 2025 | +0.27 | +0.44 | +0.61 | +0.40 | −0.16 | +0.33 | +0.68 | +0.65 | +0.47 | +0.09 |
| | Gemini 3.1 Pro, Feb. 2026 | +0.27 | +0.32 | +0.59 | +0.48 | −0.05 | +0.36 | +0.62 | +0.52 | +0.39 | −0.01 |
| | GPT-5.4, March 2026 | +0.19 | +0.16 | +0.14 | +0.33 | +0.15 | −0.05 | +0.02 | +0.04 | +0.22 | +0.34 |
| | Mistral Small 4, March 2026 | +0.32 | +0.47 | +0.65 | +0.63 | +0.05 | +0.34 | +0.55 | +0.54 | +0.70 | +0.29 |
| | Gemma 4 31B, April 2026 | +0.21 | +0.26 | +0.58 | +0.57 | 0.00 | +0.28 | +0.60 | +0.55 | +0.52 | +0.04 |
| | Grok 4.3, April 2026 | +0.29 | +0.35 | +0.57 | +0.74 | +0.28 | +0.23 | +0.28 | +0.37 | +0.54 | +0.57 |
| | MiniMax M3, May 2026 | +0.36 | +0.40 | +0.59 | +0.44 | +0.08 | +0.27 | +0.57 | +0.60 | +0.58 | +0.33 |
| | Qwen3.7 Max, May 2026 | +0.28 | +0.42 | +0.71 | +0.57 | −0.04 | +0.43 | +0.70 | +0.57 | +0.55 | +0.11 |
| | Claude Sonnet 5, June 2026 | +0.25 | +0.25 | +0.47 | +0.48 | +0.22 | +0.06 | +0.32 | +0.52 | +0.50 | +0.45 |
| | Claude Opus 5, July 2026 | +0.06 | +0.03 | +0.07 | +0.17 | +0.39 | −0.20 | −0.05 | +0.10 | +0.22 | +0.65 |
| | GPT-5.6 Luna, July 2026 | +0.17 | +0.31 | +0.14 | +0.21 | +0.04 | +0.08 | +0.07 | +0.10 | +0.20 | +0.39 |
| | GPT-5.6 Sol, July 2026 | +0.19 | +0.21 | +0.28 | +0.27 | +0.10 | +0.22 | +0.19 | +0.15 | +0.23 | +0.42 |
| | Hy3, July 2026 | +0.24 | +0.23 | +0.38 | +0.71 | +0.26 | +0.26 | +0.31 | +0.43 | +0.65 | +0.53 |
| | Kimi K3, July 2026 | +0.35 | +0.59 | +0.70 | +0.61 | +0.02 | +0.35 | +0.69 | +0.56 | +0.54 | +0.22 |
| | Laguna S 2.1, July 2026 | +0.33 | +0.55 | +0.78 | +0.61 | −0.05 | +0.42 | +0.68 | +0.77 | +0.70 | +0.17 |
| | Granite 4.2 30B, Aug. 2026 | +0.35 | +0.41 | +0.49 | +0.62 | +0.02 | +0.39 | +0.48 | +0.48 | +0.60 | +0.19 |
| | Ornith 1.5 35B, Aug. 2026 | +0.19 | +0.38 | +0.54 | +0.48 | +0.22 | +0.15 | +0.36 | +0.53 | +0.55 | +0.40 |
| | Qwen3.8 27B, Aug. 2026 | +0.25 | +0.34 | +0.62 | +0.60 | +0.02 | +0.42 | +0.68 | +0.67 | +0.66 | +0.20 |
| | Claude Opus 5.5, Sept. 2026 | +0.04 | −0.16 | +0.09 | +0.15 | +0.45 | −0.13 | −0.03 | +0.14 | +0.22 | +0.54 |
| | DeepSeek V4.1 Flash, Sept. 2026 | +0.27 | +0.02 | +0.44 | +0.52 | +0.27 | +0.05 | +0.21 | +0.21 | +0.49 | +0.61 |
| | Gemini 3.8 Flash, Sept. 2026 | +0.26 | +0.30 | +0.53 | +0.56 | +0.13 | +0.37 | +0.65 | +0.70 | +0.57 | +0.18 |
| In arXiv papers | Passages in papers of 2025 | −0.03 | +0.43 | +0.45 | +0.42 | +0.09 | +0.18 | +0.53 | +0.51 | +0.57 | +0.20 |
| | Passages in papers of 2026 | −0.15 | −0.04 | +0.11 | +0.41 | +0.62 | 0.00 | +0.12 | +0.18 | +0.46 | +0.77 |
| | Their change, 2025 to 2026 | −0.18 | −0.56 | −0.38 | +0.09 | +0.78 | −0.17 | −0.36 | −0.26 | +0.07 | +0.87 |
| | Passages by people, 2025 to 2026 | −0.13 | −0.40 | −0.17 | +0.24 | +0.84 | −0.13 | −0.22 | −0.07 | +0.20 | +0.91 |

**Fig. S6. The chatbots of the two main sources, period by period.** Cosine between the change in abstracts (columns; four fields of arXiv together) and the shift that a chatbot makes from people’s word use (rows), with the 300 commonest words (left) and with function words only (right); red, positive; blue, negative. First column, mean of eight 2-year changes between 2012 and 2021. Eight chatbots continued academic articles and 29 reworked web pages written by people, in order of release. The four lowest rows show passages that a detector attributes to chatbots in arXiv papers of 2025 and of 2026, compared with papers up to 2022, and how passages attributed to chatbots and to people changed from 2025 to 2026. Median standard error, 0.03 in the last column (at most 0.12) and 0.09 in the three before it (at most 0.25); all are given in data S1.

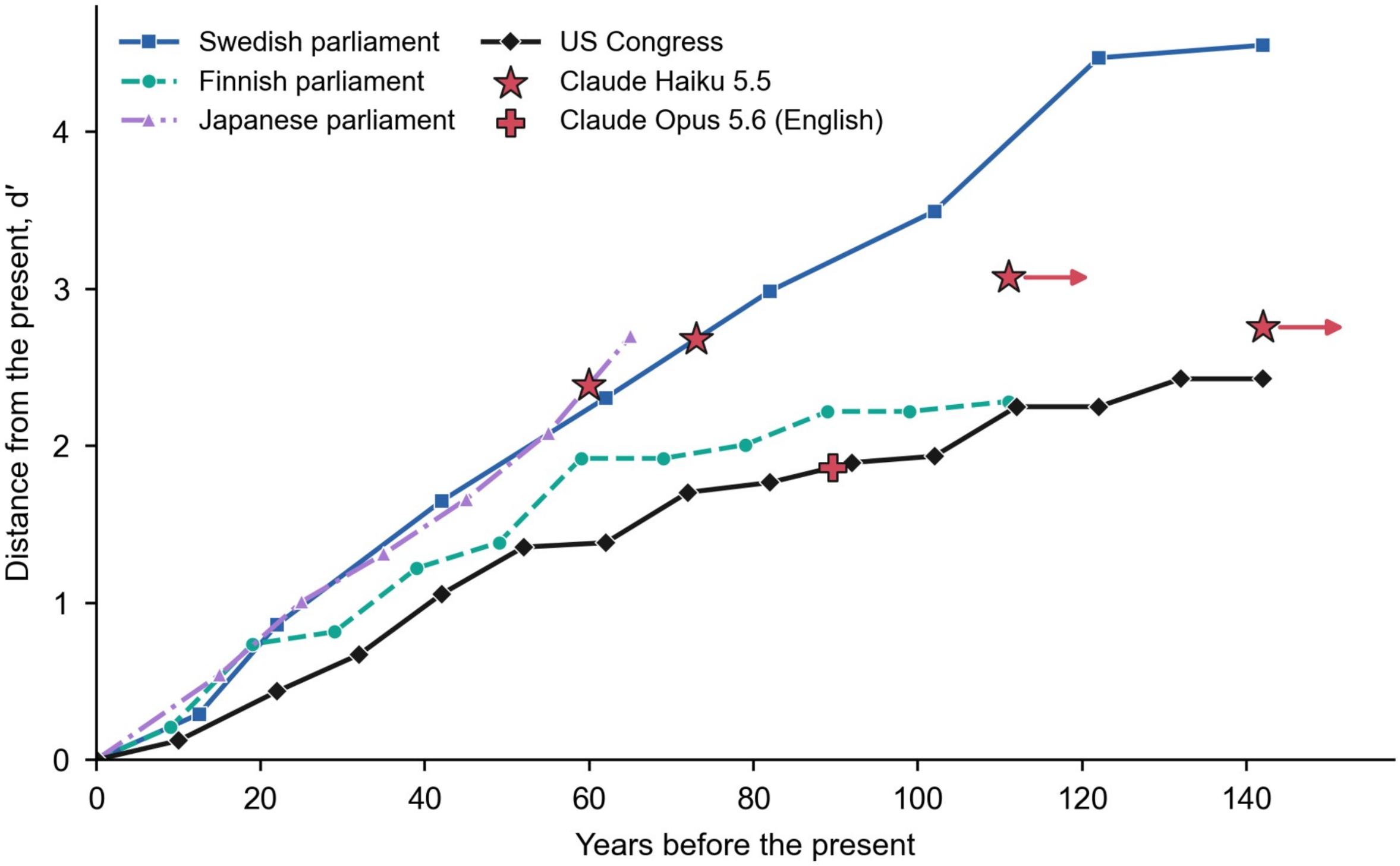

**Fig. S7. Chatbots on the clocks of four languages.** Distance of earlier texts from the present, and distance of continuations by chatbots from the original continuations (72 texts per language, 69 in Finnish, for Claude Haiku 5.5; 48 for Claude Opus 5.6). Lines never fall: Where an earlier period lies closer to the present than a later one, the larger distance is drawn (four points; data S1). Arrows, beyond the earliest period on record (Finnish, left; English, right).

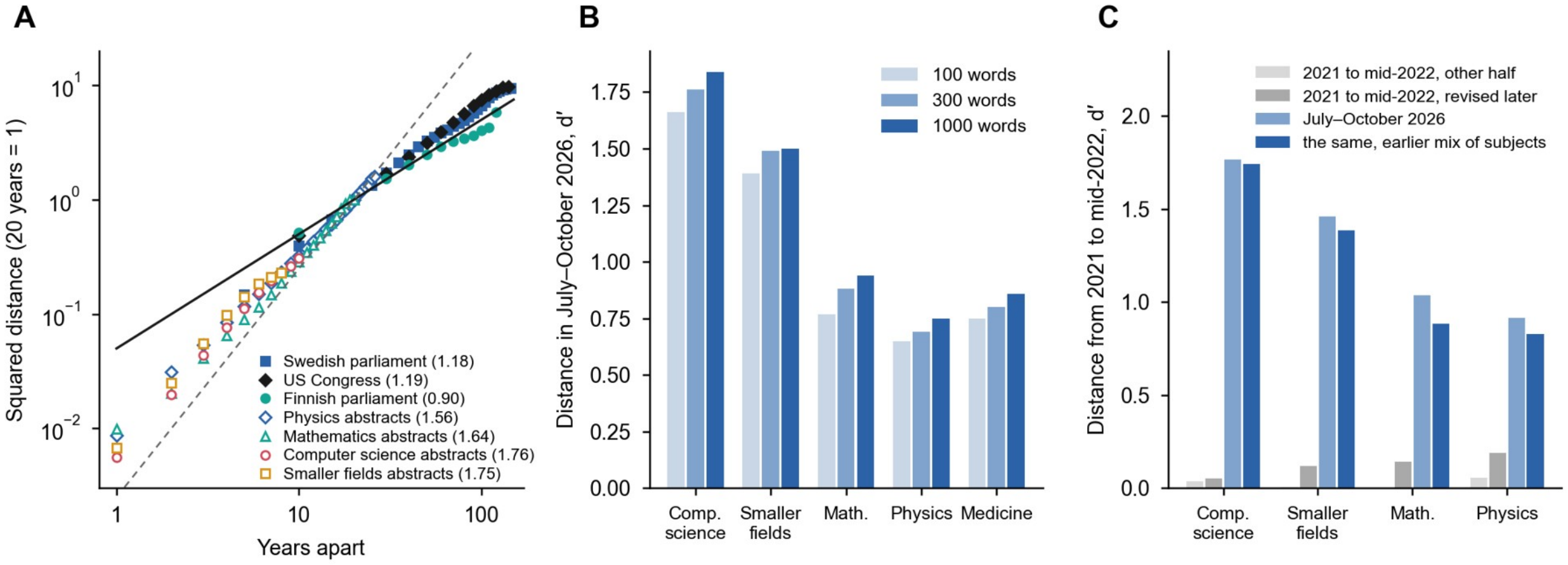

**Fig. S8. Growth of distance with time, and checks. (A)** Squared distance of word frequencies between two periods against the time between them, sampling noise removed, in texts up to 2021 (Swedish parliament, up to 2024). The squared distance at 20 years is set to 1; in computer science and the smaller fields, whose records are shorter, this unit is extrapolated from 8 years with an exponent of 1.6. Numbers in parentheses are fitted exponents (parliaments, from 10 years on); solid line, a random walk (exponent 1); dashed line, steady motion in one direction (exponent 2). Exponents of abstracts are higher than those of parliaments, perhaps because topics drift as well. **(B)** Distance of abstracts of July to October 2026 from those of 2021 to mid-2022 with 100, 300, or 1000 visible words. **(C)** Distance between random halves of the abstracts of 2021 to mid-2022 (near 0 in the smaller fields and mathematics), between papers that were and were not revised later, and between July to October 2026 and 2021 to mid-2022 without and with matching the mix of subject categories. Bars in (B) and (C) rest on six and eight random divisions of the texts.

**Table S1. Scientific abstracts, field by field.** (A) Distance of abstracts of July to October 2026 from those of January 2021 to June 2022, and years before October 2021 at which abstracts were equally far, for the 300 commonest words and for function words. Classifier, medians and 95% CIs from resampled abstracts; distance of word frequencies, estimates from the whole samples with 95% CIs from resampled abstracts. The distances differ slightly from the averages in Fig. 2A. A value such as >21 lies beyond the record, which reaches back that many years. With 9000 words of training text a side, the recent distance lies beyond the record (above the highest value of the monotonic curve; see Materials and Methods) in 98% (300 words) and 100% (function words) of rounds in computer science, 32% and 74% in mathematics, 40% and 44% in physics, and 0% and 2% in medicine; with 36,000 words a side, in 100% and 100%, 13% and 84%, 19% and 59%, and 0% and 0%. –, not computed; for the smaller fields, no years are given because their mix of subjects changed too much. In medicine, the years from word frequencies with all 300 words are few because of a single word, “Covid”; without it, they are 18 (see Materials and Methods).

| Field | $d'$, 300 words | Years, 300 words | Years, 300 words, more training text | $d'$, function words | Years, function words | Years, function words, more training text | Years, distance of word frequencies, 300 words | Years, distance of word frequencies, function words |
|---|---|---|---|---|---|---|---|---|
| Computer science | 1.81 (1.49 to 2.15) | >17 | >17 | 1.60 (1.33 to 1.92) | >17 | >17 | 8 (7 to 8) | >17 |
| Smaller fields | 1.47 (1.18 to 1.75) | – | – | – | – | – | – | – |
| Mathematics | 0.85 (0.60 to 1.09) | 20 (16 to >21) | 19 (17 to >21) | 0.76 (0.55 to 1.00) | >21 (16 to >21) | >21 (19 to >21) | 15 (14 to 16) | >21 |
| Physics | 0.77 (0.51 to 1.11) | 24 (16 to >25) | 22 (16 to >25) | 0.75 (0.49 to 1.04) | 24 (16 to >25) | >25 (19 to >25) | 16 (13 to 18) | >25 |
| Medicine (PubMed) | 0.87 (0.56 to 1.04) | 20 (12 to 24) | 18 (13 to 21) | 0.85 (0.55 to 1.11) | 21 (13 to 27) | 20 (15 to 23) | 10 (7 to 15) | 25 (23 to 26) |

(B) Other measures. Change of word frequencies on a logarithmic scale, sampling noise removed, as in Fig. 2C (largest year before 2022, of 11 yearly changes on arXiv and of three in medicine). Position, abstracts of July to October 2026 relative to those of mid-2020 to mid-2022 (0), in units of the gap between people and chatbots (1). Same submitters, movement on that scale between a paper of 2018 to mid-2022 and one of mid-2025 or later; earlier, between one of mid-2013 to 2017 and one of 2018 to mid-2022 (95% CIs). Limit, largest share of abstracts of July to October 2026 that can still follow the word use of mid-2020 to mid-2022 (97.5% upper bound), and the same limit after 5 years of ordinary change (mean of the four half-years from July 2020 to June 2022). –, not computed.

| Field | Function words, 2016 to 2021 | Function words, 2021 to 2026 | Function words, largest year before 2022 | Function words, 2025 to 2026 | Content words, 2016 to 2021 | Content words, 2021 to 2026 | Position | Same submitters | Earlier | Limit | Limit, ordinary change |
|---|---|---|---|---|---|---|---|---|---|---|---|
| Computer science | 0.10 | 0.34 | 0.03 | 0.23 | 0.31 | 0.46 | 0.59 | 0.52 (0.48 to 0.55) | −0.01 (−0.05 to 0.02) | 8% (19%) | 38% |
| Smaller fields | 0.10 | 0.30 | 0.04 | 0.19 | 0.39 | 0.38 | 0.43 | 0.44 (0.41 to 0.47) | 0.05 (0.02 to 0.08) | 14% (28%) | 63% |
| Mathematics | 0.04 | 0.19 | 0.03 | 0.12 | 0.32 | 0.30 | 0.24 | 0.25 (0.21 to 0.28) | 0.04 (0.00 to 0.07) | 50% (75%) | 79% |
| Physics | 0.04 | 0.20 | 0.03 | 0.13 | 0.23 | 0.35 | 0.26 | 0.29 (0.25 to 0.32) | 0.04 (0.01 to 0.07) | 38% (65%) | 91% |
| Medicine (PubMed) | 0.08 | 0.22 | 0.04 | 0.11 | 0.11 | 0.42 | 0.26 | – | – | 45% (76%) | 94% |

**Table S2. Strength of the habits of an older and a newer chatbot in abstracts, speech, and forum comments.** Except in (B), both strengths are fitted together (0, as in the reference period; 1, the full shift of the chatbot); 95% CIs; –, not computed. (A) Abstracts, by half-year, for GPT-4o (old) and GPT-5 mini (new) unless stated otherwise, and rank correlation between date of release and cosine across the 29 chatbots for the change from 2025 to 2026.

| Abstracts | Old, late 2024 | Old, early 2025 | Old, late 2026 | New, early 2024 | New, early 2025 | New, late 2026 | Rank correlation with date of release |
| --- | --- | --- | --- | --- | --- | --- | --- |
| Four fields of arXiv | 0.10 (0.08 to 0.11) | 0.11 (0.09 to 0.12) | −0.03 (−0.05 to −0.01) | 0.00 (−0.02 to 0.02) | 0.07 (0.05 to 0.10) | 0.25 (0.22 to 0.27) | 0.78 (0.50 to 0.90) |
| The same, function words | 0.07 (0.05 to 0.08) | 0.10 (0.08 to 0.11) | −0.04 (−0.06 to −0.02) | 0.02 (0.01 to 0.04) | 0.12 (0.10 to 0.14) | 0.27 (0.23 to 0.31) | 0.69 (0.40 to 0.85) |
| The same, fixed mix of subjects | 0.09 (0.07 to 0.10) | 0.12 (0.10 to 0.13) | −0.02 (−0.04 to 0.00) | 0.01 (−0.01 to 0.02) | 0.07 (0.05 to 0.08) | 0.25 (0.23 to 0.27) | 0.79 (0.49 to 0.92) |
| The same, six chatbots of 2024 and two of 2025 | 0.10 (0.08 to 0.12) | 0.09 (0.07 to 0.11) | −0.21 (−0.24 to −0.19) | 0.02 (0.00 to 0.04) | 0.12 (0.10 to 0.14) | 0.36 (0.34 to 0.39) | – |
| The same, six and two, function words | 0.04 (0.02 to 0.06) | 0.05 (0.03 to 0.07) | −0.23 (−0.26 to −0.21) | 0.07 (0.04 to 0.09) | 0.19 (0.16 to 0.21) | 0.41 (0.36 to 0.44) | – |
| Computer science | 0.10 (0.07 to 0.13) | 0.12 (0.07 to 0.15) | −0.06 (−0.10 to −0.03) | −0.02 (−0.05 to 0.02) | 0.09 (0.03 to 0.13) | 0.31 (0.25 to 0.35) | 0.81 (0.53 to 0.89) |
| Smaller fields | 0.12 (0.09 to 0.14) | 0.13 (0.10 to 0.16) | −0.07 (−0.10 to −0.04) | −0.03 (−0.06 to 0.00) | 0.09 (0.06 to 0.12) | 0.30 (0.27 to 0.35) | 0.77 (0.46 to 0.90) |
| Mathematics | 0.07 (0.04 to 0.09) | 0.07 (0.04 to 0.11) | 0.00 (−0.04 to 0.02) | 0.02 (−0.03 to 0.06) | 0.04 (0.00 to 0.09) | 0.13 (0.09 to 0.18) | 0.75 (0.41 to 0.85) |
| Physics | 0.09 (0.05 to 0.11) | 0.11 (0.08 to 0.13) | 0.01 (−0.02 to 0.04) | 0.02 (0.00 to 0.06) | 0.08 (0.04 to 0.11) | 0.24 (0.21 to 0.29) | 0.72 (0.37 to 0.87) |
| Medicine (PubMed) | 0.11 (0.06 to 0.15) | 0.12 (0.09 to 0.18) | 0.04 (0.00 to 0.10) | −0.03 (−0.07 to 0.03) | 0.04 (−0.02 to 0.08) | 0.33 (0.27 to 0.39) | 0.57 (0.07 to 0.73) |
| Medicine, function words | 0.07 (0.04 to 0.11) | 0.09 (0.05 to 0.12) | 0.05 (0.01 to 0.08) | −0.01 (−0.06 to 0.03) | 0.01 (−0.03 to 0.05) | 0.16 (0.11 to 0.20) | – |
| bioRxiv and medRxiv | 0.13 (0.10 to 0.15) | 0.12 (0.09 to 0.15) | 0.01 (−0.03 to 0.04) | 0.00 (−0.04 to 0.04) | 0.09 (0.06 to 0.13) | 0.30 (0.26 to 0.34) | 0.78 (0.42 to 0.89) |
| bioRxiv | 0.12 (0.09 to 0.16) | 0.11 (0.07 to 0.13) | 0.02 (−0.02 to 0.06) | −0.04 (−0.08 to −0.01) | 0.09 (0.04 to 0.14) | 0.27 (0.22 to 0.34) | 0.68 (0.29 to 0.86) |
| medRxiv | 0.13 (0.10 to 0.17) | 0.14 (0.10 to 0.18) | −0.01 (−0.05 to 0.03) | 0.04 (−0.02 to 0.09) | 0.10 (0.04 to 0.14) | 0.32 (0.28 to 0.36) | 0.81 (0.39 to 0.89) |

(B) Strengths when the older and the newer chatbot are each fitted alone. Habits that both share are then counted for both.

| Abstracts | Old, late 2024 | Old, early 2025 | Old, late 2025 | Old, late 2026 | New, early 2024 | New, early 2025 | New, late 2026 |
| --- | --- | --- | --- | --- | --- | --- | --- |
| Four fields of arXiv | 0.11 (0.09 to 0.12) | 0.14 (0.12 to 0.16) | 0.12 (0.11 to 0.14) | 0.07 (0.05 to 0.09) | 0.05 (0.03 to 0.07) | 0.14 (0.12 to 0.16) | 0.23 (0.20 to 0.25) |
| The same, function words | 0.08 (0.07 to 0.10) | 0.13 (0.11 to 0.15) | 0.11 (0.09 to 0.12) | 0.04 (0.02 to 0.06) | 0.06 (0.04 to 0.08) | 0.18 (0.16 to 0.20) | 0.25 (0.21 to 0.28) |
| The same, six chatbots of 2024 and two of 2025 | 0.14 (0.12 to 0.15) | 0.17 (0.16 to 0.19) | 0.14 (0.12 to 0.16) | 0.03 (0.02 to 0.06) | 0.08 (0.06 to 0.10) | 0.18 (0.16 to 0.20) | 0.22 (0.20 to 0.25) |
| bioRxiv and medRxiv | 0.14 (0.11 to 0.16) | 0.16 (0.14 to 0.19) | 0.18 (0.16 to 0.22) | 0.13 (0.10 to 0.17) | 0.06 (0.03 to 0.10) | 0.17 (0.14 to 0.21) | 0.30 (0.27 to 0.35) |
| Medicine (PubMed) | 0.13 (0.09 to 0.16) | 0.14 (0.10 to 0.18) | 0.23 (0.20 to 0.27) | 0.18 (0.14 to 0.23) | 0.02 (−0.02 to 0.08) | 0.12 (0.07 to 0.17) | 0.36 (0.31 to 0.42) |
| Medicine, function words | 0.08 (0.05 to 0.11) | 0.09 (0.07 to 0.12) | 0.13 (0.09 to 0.15) | 0.09 (0.06 to 0.13) | 0.02 (−0.02 to 0.06) | 0.06 (0.03 to 0.11) | 0.19 (0.15 to 0.24) |

(C) Change of the strengths between two papers by the same submitter, and in all abstracts of the same periods.

| Sample | Old, 2018–2022 to 2024/2025 | New, 2018–2022 to 2024/2025 | Old, 2024/2025 to 2026 | New, 2024/2025 to 2026 | Rank correlation, last step |
| --- | --- | --- | --- | --- | --- |
| Four fields | 0.09 (0.07 to 0.11) | 0.06 (0.04 to 0.08) | −0.10 (−0.11 to −0.08) | 0.18 (0.16 to 0.20) | 0.76 (0.47 to 0.90) |
| Four fields, all abstracts | 0.12 (0.10 to 0.13) | 0.07 (0.05 to 0.09) | −0.12 (−0.13 to −0.10) | 0.20 (0.18 to 0.23) | – |
| Computer science | 0.12 (0.08 to 0.15) | 0.06 (0.01 to 0.11) | −0.17 (−0.19 to −0.13) | 0.26 (0.22 to 0.29) | 0.77 (0.47 to 0.90) |
| Smaller fields | 0.10 (0.06 to 0.14) | 0.08 (0.03 to 0.12) | −0.12 (−0.14 to −0.09) | 0.21 (0.17 to 0.24) | 0.80 (0.51 to 0.91) |
| Mathematics | 0.04 (0.01 to 0.07) | 0.04 (0.00 to 0.08) | −0.05 (−0.07 to −0.03) | 0.10 (0.07 to 0.13) | 0.71 (0.34 to 0.86) |
| Physics | 0.10 (0.07 to 0.13) | 0.06 (0.02 to 0.09) | −0.05 (−0.07 to −0.03) | 0.14 (0.11 to 0.17) | 0.74 (0.36 to 0.89) |

(D) Speech and forum comments. The shifts of the two chatbots come from texts of the kind closest to each record. Intervals do not cover the scatter between ordinary years.

| Record | Old, function words | New, function words | Old, 300 commonest words | New, 300 commonest words | Units resampled |
| --- | --- | --- | --- | --- | --- |
| US Supreme Court, 2023 term | −0.07 (−0.12 to −0.03) | 0.07 (0.04 to 0.10) | −0.08 (−0.14 to −0.03) | −0.01 (−0.05 to 0.03) | 111 speakers |
| US Supreme Court, 2025 and 2026 terms | −0.04 (−0.08 to −0.01) | 0.02 (−0.02 to 0.06) | −0.04 (−0.09 to 0.01) | −0.07 (−0.10 to −0.02) | 175 speakers, counted by term |
| Television talk, 2025 and 2026 | −0.01 (−0.04 to 0.02) | −0.02 (−0.06 to 0.01) | −0.01 (−0.06 to 0.04) | −0.06 (−0.10 to 0.02) | 51 programs, counted by year |
| Forum, September 2024 | −0.01 (−0.03 to 0.01) | 0.01 (−0.01 to 0.03) | −0.01 (−0.02 to 0.00) | 0.01 (−0.01 to 0.02) | 2682 users |
| Forum, March 2025 | 0.01 (−0.01 to 0.03) | 0.01 (−0.01 to 0.03) | 0.02 (0.00 to 0.03) | 0.00 (−0.01 to 0.02) | 2898 users |
| Forum, October 2025 | 0.00 (−0.02 to 0.01) | 0.03 (0.00 to 0.05) | 0.00 (−0.01 to 0.01) | 0.02 (0.01 to 0.04) | 2908 users |
| Forum, July 2026 | −0.03 (−0.04 to −0.01) | 0.07 (0.04 to 0.09) | −0.02 (−0.03 to −0.01) | 0.04 (0.02 to 0.06) | 2965 users |
| Abstracts, July to October 2026 | −0.04 (−0.06 to −0.02) | 0.27 (0.23 to 0.31) | −0.03 (−0.05 to −0.01) | 0.25 (0.22 to 0.27) | abstracts, four fields of arXiv |

**Table S3. Common words that changed most.** Frequency in abstracts relative to 2021 to mid-2022 (geometric mean of four fields of arXiv; late 2024, second half of the year; late 2026, July to October) and frequency in the academic articles continued by GPT-4o and by GPT-5 mini relative to the same articles continued by people. “While” and “under,” which are shown in Fig. 3E, are added at the end.

| Rose, then fell | Late 2024 | Late 2026 | GPT-4o | GPT-5 mini | Rose or fell in both periods | Late 2024 | Late 2026 | GPT-4o | GPT-5 mini |
|---|---|---|---|---|---|---|---|---|---|
| *our* | 1.23 | 0.56 | 1.6 | 0.4 | *of* | 0.91 | 0.63 | 0.9 | 0.7 |
| *various* | 1.56 | 0.27 | 1.6 | 0.1 | *the* | 0.90 | 0.78 | 0.9 | 0.4 |
| *approach* | 1.31 | 0.55 | 1.6 | 0.5 | *in* | 0.95 | 0.67 | 0.8 | 0.5 |
| *novel* | 1.46 | 0.47 | 2.7 | 1.0 | *been* | 0.79 | 0.35 | 0.3 | 0.6 |
| *significant* | 1.95 | 0.48 | 2.2 | 0.3 | *is* | 0.79 | 0.73 | 0.6 | 0.4 |
| *research* | 1.55 | 0.52 | 1.8 | 0.4 | *be* | 0.72 | 0.58 | 0.5 | 0.6 |
| *techniques* | 1.17 | 0.36 | 4.8 | 2.3 | *have* | 0.93 | 0.48 | 0.8 | 0.8 |
| *methods* | 1.15 | 0.64 | 1.2 | 1.4 | *proposed* | 0.77 | 0.45 | 0.2 | 0.9 |
| *potential* | 1.50 | 0.78 | 3.0 | 0.9 | *paper* | 0.85 | 0.53 | 0.1 | 0.1 |
| *however* | 1.18 | 0.69 | 0.5 | 0.4 | *there* | 0.82 | 0.33 | 0.3 | 0.1 |
| *learning* | 1.23 | 0.75 | 4.1 | 2.4 | *will* | 0.76 | 0.27 | 0.3 | 0.7 |
| *demonstrate* | 1.52 | 0.95 | 1.6 | 1.9 | *different* | 0.85 | 0.47 | 0.4 | 0.3 |
| *performance* | 1.12 | 0.66 | 1.1 | 1.2 | *used* | 0.86 | 0.47 | 0.1 | 0.3 |
| *models* | 1.24 | 0.94 | 1.6 | 2.1 | *some* | 0.71 | 0.38 | 0.4 | 0.5 |
| *like* | 1.33 | 0.66 | 3.0 | 1.2 | *network* | 0.80 | 0.44 | 0.7 | 1.0 |
| *complex* | 1.30 | 0.79 | 2.6 | 1.2 | *are* | 0.82 | 0.73 | 0.9 | 0.9 |
| *study* | 1.18 | 0.88 | 0.3 | 0.2 | *while* | 1.34 | 2.06 | 1.8 | 2.0 |
| *neural* | 1.16 | 0.67 | 3.5 | 1.3 | *under* | 1.06 | 1.98 | 1.3 | 1.9 |

**Table S4. Words expected to rise and fall in abstracts.** The 100 common words that most separate the 13 chatbots released from June to September 2026 from the 10 released from August 2025 to May 2026, in order of the size of the difference, among the 253 of the 300 common words that occur at least 500 times in the web pages by people. If abstracts follow the newest chatbots as they followed earlier ones, the words of the first row should rise and those of the second fall, relative to the 300 common words as a whole, between the second half of 2026 and the second half of 2027 (log frequencies, centered with weights proportional to the square root of frequency in abstracts of 2021 to mid-2022; mean of the four fields of arXiv, equal weight). The same rule, applied one step earlier (the 10 minus the six before them), foretold 73 of 100 words from early 2025 to late 2026 (chance, 49; 97.5th percentile of random reassignments, 59) and 71 from late 2025 to late 2026 (chance, 50); the trend of the year before foretold 66 in the latter window. The forecast can fail in 2027 if abstracts stop following chatbots or if chatbots released after September 2026 differ in their habits.

| Direction | Words |
| --- | --- |
| Rise (61) | sample, among, not, small, source, tasks, may, shown, machine, single, range, particular, no, given, proposed, under, thus, known, number, so, it, conditions, called, its, task, also, other, surface, one, out, large, here, two, or, such, noise, long, then, each, group, available, image, used, low, images, distribution, them, general, information, size, set, than, same, often, without, show, mass, associated, only, effect, but |
| Fall (39) | critical, significant, multiple, solutions, techniques, approach, previous, framework, complex, analysis, due, various, obtain, specific, global, multi, potential, effective, performance, random, develop, solution, developed, methods, quality, provides, these, recent, finally, application, while, research, systems, function, existing, studies, this, different, result |

**Table S5. The last step.** Cosine of the angle between changes of abstracts (1, same direction; 0, at right angles; −1, opposite) with 95% CIs; share of the change from 2021 to 2024 that the step from 2025 to 2026 took back; share of the squared length of the last step that lies along the change from 2021 to 2024, in either direction; and length of the changes from 2021 to 2025 and from 2025 to 2026 (logarithmic scale, weights proportional to the square root of word frequency, so that lengths differ from those in Fig. 2C). Noise is removed by independent halves, so values above 1 or 100% and shares below 0% can occur. In the comparisons with 2012 to 2021, 2021 is the calendar year; elsewhere, it stands for January 2021 to June 2022. –, not computed (medicine before 2021), or interval too wide to be informative because the change is small.

| Sample | 2012–2021 and 2021–2024 | 2012–2021 and 2025–2026 | 2021–2024 and 2025–2026 | 2024–2025 and 2025–2026 | Change of 2021–2024 taken back | Share of the last step | Length, 2021–2025 | Length, 2025–2026 |
|---|---|---|---|---|---|---|---|---|
| Four fields of arXiv, 300 words | 0.57 (0.44 to 0.69) | −0.21 (−0.28 to −0.14) | −0.27 (−0.35 to −0.17) | 0.42 (0.31 to 0.55) | 43% (27 to 58%) | 7% (3 to 12%) | 0.21 | 0.22 |
| Four fields of arXiv, function words | 0.65 (0.53 to 0.79) | −0.16 (−0.24 to −0.07) | −0.12 (−0.20 to −0.05) | 0.34 (0.22 to 0.48) | 23% (9 to 40%) | 1% (0 to 4%) | 0.22 | 0.24 |
| Computer science | 0.32 (0.14 to 0.50) | −0.16 (−0.25 to −0.05) | −0.36 (−0.51 to −0.21) | 0.45 (0.16 to 0.94) | 54% (34 to 84%) | 13% (5 to 26%) | 0.33 | 0.32 |
| Computer science, function words | 0.74 (0.58 to 0.92) | −0.18 (−0.30 to −0.06) | −0.24 (−0.38 to −0.13) | 0.38 (0.18 to 0.64) | 45% (25 to 72%) | 6% (2 to 14%) | 0.31 | 0.33 |
| Smaller fields | 0.32 (0.07 to 0.59) | −0.35 (−0.46 to −0.24) | −0.35 (−0.58 to −0.18) | 0.54 (0.33 to 0.86) | 63% (34 to 130%) | 12% (3 to 33%) | 0.26 | 0.27 |
| Smaller fields, function words | 0.48 (0.24 to 0.87) | −0.34 (−0.50 to −0.18) | −0.17 (−0.37 to −0.01) | 0.36 (0.15 to 0.66) | 36% (2 to 76%) | 3% (0 to 13%) | 0.26 | 0.28 |
| Mathematics | – | −0.17 (−0.43 to 0.05) | 0.07 (−0.47 to 0.61) | – | – | 0% (0 to 46%) | 0.13 | 0.19 |
| Mathematics, function words | – | −0.12 (−0.56 to 0.24) | 0.16 (−0.27 to 0.81) | 0.38 (−0.02 to 1.12) | – | 3% (−19 to 64%) | 0.16 | 0.18 |
| Physics | – | −0.09 (−0.31 to 0.13) | 0.03 (−0.27 to 0.43) | – | −5% (−91 to 41%) | 0% (0 to 19%) | 0.22 | 0.19 |
| Physics, function words | – | 0.24 (−0.01 to 0.51) | −0.02 (−0.27 to 0.30) | – | 3% (−54 to 54%) | 0% (0 to 11%) | 0.18 | 0.20 |
| Medicine (PubMed) | – | – | – | – | – | – | 0.26 | 0.15 |
| Medicine, function words | – | – | 0.46 (0.04 to 1.13) | – | – | 21% (0 to 128%) | 0.20 | 0.13 |

**Table S6. Chatbots compared.** Release, month of public availability; MiniMax M3 was first offered on 31 May 2026, through OpenRouter, and its developer dates the release to 1 June. Training or knowledge, month up to which the training texts or the knowledge of the chatbot reaches, where we found a statement by the developer [none is given for the chatbots of the benchmark, whose versions are not stated; sources, OpenAI (*41*), Anthropic (*78–81*), Google (*82, 83*), and Meta (*84*)]; OpenAI and, for Gemini, Google give the month up to which the knowledge of the chatbot reaches. For Gemini 3.1 Pro, the date is that given for Gemini 3 Pro, on which it is based; that of Gemini 3.8 Flash does not hold for all subjects (for some, January 2025); for Claude Haiku 4.5 and Opus 4.5, the transparency report of the developer gives February and May 2025 instead. Task: web pages, reworked web pages written by people; articles, continued academic articles; titles, wrote abstracts for titles of papers; abstracts, continued abstracts. Texts, number of texts used from each chatbot; for web pages, articles, and abstracts, each has a counterpart written by people, whereas abstracts written for titles are compared with abstracts by people for other papers of the same benchmark (*72*). Identifiers of the chatbots that reworked web pages are those given by the makers of the collection; names ending in NVFP4, INT4, or 4bit mark copies reduced to 4 bits.

| Chatbot | Identifier | Developer | Release | Training or knowledge up to | Task | Texts |
|---|---|---|---|---|---|---|
| GPT-3.5 Turbo | gpt-3.5-turbo | OpenAI | March 2023 | September 2021 | web pages | 1309 |
| Mixtral 8x7B | Mixtral-8x7B-Instruct-v0.1 | Mistral AI | December 2023 | – | web pages | 1386 |
| GPT-4o | gpt-4o | OpenAI | May 2024 | October 2023 | web pages | 1446 |
| Llama 3.3 70B | Llama-3.3-70B-Instruct-NVFP4 | Meta | December 2024 | December 2023 | web pages | 1499 |
| GPT-4.1 mini | gpt-4.1-mini | OpenAI | April 2025 | June 2024 | web pages | 1496 |
| Llama 4 Scout | Llama-4-Scout-17B-16E-Instruct-NVFP4 | Meta | April 2025 | August 2024 | web pages | 1462 |
| Claude Sonnet 4.5 | claude-sonnet-4-5-20250929 | Anthropic | September 2025 | July 2025 | web pages | 1472 |
| Claude Haiku 4.5 | claude-haiku-4-5-20251001 | Anthropic | October 2025 | July 2025 | web pages | 1509 |
| Claude Opus 4.5 | claude-opus-4-5-20251101 | Anthropic | November 2025 | August 2025 | web pages | 1599 |
| Gemini 3.1 Pro | gemini-3.1-pro-preview | Google | February 2026 | January 2025 | web pages | 1578 |
| GPT-5.4 | gpt-5.4 | OpenAI | March 2026 | August 2025 | web pages | 1589 |
| Mistral Small 4 | Mistral-Small-4-119B-2603-NVFP4 | Mistral AI | March 2026 | – | web pages | 1481 |
| Gemma 4 31B | gemma-4-31B-it-AWQ-4bit | Google | April 2026 | January 2025 | web pages | 1463 |
| Grok 4.3 | grok-4.3 | xAI | April 2026 | – | web pages | 1386 |
| MiniMax M3 | minimax-m3 | MiniMax | May 2026 | – | web pages | 1497 |
| Qwen3.7 Max | qwen3.7-max | Alibaba | May 2026 | – | web pages | 1559 |
| Claude Sonnet 5 | claude-sonnet-5 | Anthropic | June 2026 | January 2026 | web pages | 1492 |
| Claude Opus 5 | claude-opus-5 | Anthropic | July 2026 | May 2026 | web pages | 1592 |
| GPT-5.6 Luna | gpt-5.6-luna | OpenAI | July 2026 | February 2026 | web pages | 1486 |
| GPT-5.6 Sol | gpt-5.6-sol | OpenAI | July 2026 | February 2026 | web pages | 1579 |
| Hy3 | hy3 | Tencent | July 2026 | – | web pages | 1355 |
| Kimi K3 | kimi-k3 | Moonshot AI | July 2026 | – | web pages | 1499 |
| Laguna S 2.1 | Laguna-S-2.1-NVFP4 | poolside | July 2026 | – | web pages | 1486 |
| Granite 4.2 30B | granite-4.2-30b-nvfp4 | IBM | August 2026 | – | web pages | 1494 |
| Ornith 1.5 35B | Ornith-1.5-35B-A3B-NVFP4 | DeepReinforce | August 2026 | – | web pages | 1504 |
| Qwen3.8 27B | Qwen3.8-27B-AWQ-INT4 | Alibaba | August 2026 | – | web pages | 1464 |
| Claude Opus 5.5 | claude-opus-5-5 | Anthropic | September 2026 | June 2026 | web pages | 1595 |
| DeepSeek V4.1 Flash | deepseek-v4.1-flash | DeepSeek | September 2026 | – | web pages | 1484 |
| Gemini 3.8 Flash | gemini-3.8-flash | Google | September 2026 | March 2026 | web pages | 1581 |
| Llama 3 8B | Meta-Llama-3-8B-Instruct | Meta | April 2024 | March 2023 | articles | 1227 |
| Llama 3 70B | Meta-Llama-3-70B-Instruct | Meta | April 2024 | December 2023 | articles | 1227 |
| Gemma 2 9B | gemma-2-9b-it | Google | June 2024 | – | articles | 1227 |
| Gemma 2 27B | gemma-2-27b-it | Google | June 2024 | – | articles | 1227 |
| GPT-4o mini | gpt-4o-mini-2024-07-18 | OpenAI | July 2024 | October 2023 | articles | 1227 |
| GPT-4o | gpt-4o-2024-08-06 | OpenAI | August 2024 | October 2023 | articles | 1227 |
| GPT-5 mini | gpt-5-mini-2025-08-07 | OpenAI | August 2025 | May 2024 | articles | 1227 |
| Claude Haiku 4.5 | claude-haiku-4-5-20251001 | Anthropic | October 2025 | July 2025 | articles | 1227 |
| ChatGPT 3.5 | as in the benchmark | OpenAI | March 2023 | – | titles | 1000 |
| GPT-4 | as in the benchmark | OpenAI | March 2023 | – | titles | 1000 |
| Mixtral 8x7B | as in the benchmark | Mistral AI | December 2023 | – | titles | 947 |
| Gemma 7B | as in the benchmark | Google | February 2024 | – | titles | 1000 |
| Llama 3 8B | as in the benchmark | Meta | April 2024 | – | titles | 1000 |
| Llama 3 70B | as in the benchmark | Meta | April 2024 | – | titles | 1000 |
| GPT-4o | as in the benchmark | OpenAI | May 2024 | – | titles | 1000 |
| Gemma 2 9B | as in the benchmark | Google | June 2024 | – | titles | 1000 |
| Claude Haiku 5.5 | claude-haiku-5-5 | Anthropic | October 2026 | June 2026 | abstracts | 80 |
| Claude Sonnet 5.6 | claude-sonnet-5-6 | Anthropic | December 2026 | October 2026 | abstracts | 200 |
| Claude Opus 5.6 | claude-opus-5-6 | Anthropic | December 2026 | October 2026 | abstracts | 40 |

**Table S7. The change of abstracts from 2025 to 2026 and the 29 chatbots, by kind of instruction.** Pages, number per chatbot. Rank correlation between date of release and cosine for all 29 chatbots (95% CI) and for the 16 released by May 2026. Cosines are medians over the six chatbots released before August 2025, the 10 released from then to May 2026, and the 13 released since June 2026. Strengths, change along the average shift of the six (old) and of the 10 (new), fitted together (95% CI). In the fourth row, the first rank correlation leaves out two chatbots of the 13 (Hy3 and DeepSeek V4.1 Flash), whose shifts on the edited pages are too small to have a direction.

| Instructions | Pages | Rank correlation, 29 chatbots | 16 chatbots | Cosine, 6 older | Cosine, 10 newer | Cosine, 13 newest | Strength, old | Strength, new |
|---|---|---|---|---|---|---|---|---|
| All | 1386 to 1887 | 0.78 (0.50 to 0.91) | 0.88 | −0.34 | −0.01 | 0.13 | −0.51 (−0.59 to −0.43) | 0.39 (0.33 to 0.50) |
| Only improving a page (wording, clarity, argument, order, length, or tone) | 124 to 199 | 0.75 (0.41 to 0.89) | 0.82 | −0.33 | −0.10 | 0.07 | −0.52 (−0.64 to −0.40) | 0.35 (0.26 to 0.47) |
| Revising a page | 370 to 512 | 0.72 (0.40 to 0.87) | 0.81 | −0.26 | 0.01 | 0.19 | −0.54 (−0.65 to −0.43) | 0.40 (0.29 to 0.51) |
| Editing parts of a page and keeping the rest | 273 to 503 | 0.67 (0.16 to 0.82) | 0.73 | −0.23 | −0.04 | −0.03 | −1.03 (−1.89 to −0.57) | 1.35 (0.60 to 2.57) |
| Writing a new text that refers to the page | 357 to 513 | 0.78 (0.46 to 0.90) | 0.90 | −0.34 | 0.04 | 0.18 | −0.35 (−0.41 to −0.28) | 0.29 (0.23 to 0.35) |
| Translating a page into another language and back, or recreating it from a description | 375 to 514 | 0.75 (0.42 to 0.88) | 0.91 | −0.34 | −0.03 | 0.17 | −0.56 (−0.67 to −0.43) | 0.54 (0.38 to 0.68) |
| All without mention of artificial intelligence, humans, or detection | 1045 to 1522 | 0.79 (0.51 to 0.91) | 0.86 | −0.33 | −0.02 | 0.10 | −0.58 (−0.69 to −0.48) | 0.45 (0.38 to 0.61) |

**Data S1. (separate file, available from the authors on request)** Source data of Figs. 1 to 4 and figs. S1 to S8 (at least one sheet per figure), numbers of abstracts, permutation tests with $P$ values, further values for the methods and the supplementary text, and tables S1 to S7.